\documentclass[12pt]{article}
\usepackage[utf8]{inputenc}
\usepackage[T1]{fontenc}
\usepackage{amsmath, amsthm, enumitem}
\usepackage{graphicx}
\usepackage{amsmath,amssymb}
\usepackage{booktabs}
\usepackage{float}
\usepackage{hyperref}
\usepackage{fancyhdr}
\usepackage{subcaption}
\usepackage{titlesec}
\usepackage{lipsum}
\usepackage{listings}
\usepackage{xcolor}
\usepackage[round]{natbib}
\usepackage{url} 
\DeclareMathAlphabet      {\mathbfit}{OML}{cmm}{b}{it}

\DeclareMathAlphabet      {\mathbfit}{OML}{cmm}{b}{it}
\theoremstyle{thmstyleone}%
\theoremstyle{thmstyletwo}%

\theoremstyle{thmstylethree}%
\begin{document}
\allowdisplaybreaks
\title{Model based clustering of incomplete functional data}

\author{Cristina Anton,$^1$  Valeria Cardona Velásquez$^2$ Mariana Sandoval Garzón$^3$} 
\date{$^1$Department of Mathematics and Statistics, MacEwan University, 
103C, 10700-104 Ave., Edmonton, AB T5J 4S2, Canada, email: \texttt{popescuc@macewan.ca}\\
$^2$School of Applied Sciences and Engineering, Universidad EAFIT, Medellín, Colombia, email: \texttt{vcardonav@eafit.edu.co} \\
$^3$School of Sciences and Engineering, Universidad del Rosario, Calle 12C N.º 6-25, Bogotá, Colombia, email:
\texttt{mariana.sandovalg@urosario.edu.co}\\
$^4$Department of Mathematics and Statistics, }
\maketitle
\begin{abstract}
Missing values occur in many real-world functional data. Here, we extend  the funHDDC clustering method to accommodate data sets with values missing at random. We define a family of latent mixture models and perform imputation and maximum-likelihood estimation simultaneously. We develop an Expectation Maximization (EM) algorithm for parameter estimation. We illustrate the performance of the proposed method for  simulated data, gene expression data, and Canadian weather data.  
\end{abstract}
\section{Introduction}
Advances in technology have led to the widespread collection of high-frequency functional data, such as sensor-recorded health and fitness signals and weather measurements. Clustering is often a first step in exploring such data sets by grouping similar observations together.  However, missing observations frequently occur because of factors such as participant refusal, attrition, sensor malfunction, or incomplete records. In this paper, we propose a  model-based clustering method for functional data with missing observations.

Considerable research has been devoted to the clustering of functional data (see \cite{JacquesPreda:2014} for a survey of existing methods). Nonetheless, the development of model-based clustering approaches is challenging in the functional setting because functional observations lie in an infinite-dimensional space, for which the notion of a probability density function is generally not well defined \citep{DelaigleHall:2010}. The approach used for the functional high dimensional data clustering (funHDDC) method proposed in  \citealp{ BouveyronJacques:2011}, \citealp{SchmutzJacquesBouveyronChezeMartin:2020}  is to do a decomposition of the functional data in a basis of functions (such as Fourier basis, B-splines, etc.), and then  use a probabilistic  model for the basis coefficients.   We extends  funHDDC to clustering functional data with missing observations, and we fit mixtures of Gaussian distributions to the basis coefficients.

Here  we consider the class of models where the observed data alone is sufficient for obtaining valid inference, more exactly missing completely at random (MCAR) or missing at random (MAR) mechanisms \citep{Rubin:1976}. For MCAR  the missing data model is independent from both the observed and missing data, while for MAR the missing data model is governed only by the observed data and it  does not depend on the missing values. Common approaches for handling MAR data are case deletion (which may yield biased estimates), imputation of the missing values prior to analysis, and likelihood-based methods that address missingness through an explicit statistical model (\citealp{LittleRubin:2020}, \citealp{Buuren:2021}). We consider a likelihood-based method, more exactly the expectation-maximization (EM) algorithm. 

Since model-based clustering can be formulated as an incomplete-data problem, a natural approach is to adapt  the EM algorithm to accommodate data sets with missing values. For multivariate data, this idea has been used in model-based clustering via mixtures of multivariate normal
distributions  in \cite{GhahramaniJordan:1994}, \cite{LinLiHo:2006}, \cite{Serafini:2020}. It was also extended to mixtures of other distributions, for example  mixtures of t-distributions (\citealp{WangZhangLuoWei:2004}, \citealp{LinHoShen:2009}) or contaminated normal distributions (\citealp{TongTortora:2022}, \citealp{TongTortora:2024}).

There are not many papers regarding clustering incomplete functional data. One approach is  to apply methods specific to multivariate data with missing values to a discretization of the functional data. For example we can apply k-POD \citep{ChiChiBaraniuk:2016}, an extension of  the k-means clustering method to multivariate data with missing values, or the model based clustering methods for incomplete data  presented in the papers mentioned in the previous paragraph and included in the R package MixtureMissing \citep{TongTartora:2025}. However,   depending on the discretization of the functional data, high dimensionality might become a problem. Alternatively a two-stages approach is to impute the missing values and then to apply a clustering method for functional data, such as funHDDC. For imputation, the FPCA (Functional Principal Component Analysis) function in the fdapace R package uses the PACE (Principal Analysis by Conditional Expectation) algorithm to recover the most likely scores. The smoothed mean function and principal component reconstruction can be evaluated at any time point, so we can impute the missing values. Because it involves two stages, this approach can become computationally expensive. 

Here we use  a different approach that perform imputation and maximum-likelihood estimation simultaneously. We extend the approach used for the funHDDC (\citealp{ BouveyronJacques:2011}, \citealp{SchmutzJacquesBouveyronChezeMartin:2020}) to clustering functional data with missing values. We use multivariate functional principal component analysis (MFPCA)  \citep{JacquesPreda2:2014} and we assume that the scores have  multivariate normal distributions. Similarly with the approach used for multivariate data (\citealp{GhahramaniJordan:1994}, \citealp{LinLiHo:2006}), we propose a variant of the EM algorithm adapted for missing data.  The proposed algorithm is computationally efficient, as all parameter updates are obtained in closed form, thus avoiding numerical optimization in the M-step.  We consider several parsimonious models by imposing  within-group and between-group parameter constraints.

The paper is organized as follows. In the next section we present the the functional latent mixture models for incomplete data. Section \ref{sect3} includes the proposed EM algorithm. Section \ref{sect4} presents applications for simulated and real-world data and a discussion of the performance of the proposed approach. Finally, in Section \ref{sect5} we provide concluding remarks and future directions. 
\section{The functional latent mixture models for incomplete data}
We assume that the  $n$ curves $\{{\mathbfit{X}}_1,\ldots,{\mathbfit{X}}_n\}$ are independent realizations of a $L^2$- continuous stochastic process  such that $X_i\in L^2[0,T]$ $=\{f:[0,T]\rightarrow \mathbb{R}, \int_{[0,T]} f^2(t)dt<\infty\}$, $i=1,\ldots, n$ \citep{JacquesPreda1:2014}.  We assume that the curves belong to a finite dimensional space, and we have:
\begin{equation}
X_i(t)
=
\sum_{j=1}^{R}
c_{ij}\phi_j(t),\label{eqfirst}
\end{equation}
where $\{\phi_j\}_{1\le j\le R_s}$ is the basis, $c_{ij}$ are the coefficients, and $R$ is the number of basis functions. The choice  and the number of the basis functions depends on the data \citep{SchmutzJacquesBouveyronChezeMartin:2020}. Here we consider Fourier and B-splines bases  for smooth curves.

We rewrite \eqref{eqfirst} as
\begin{align}
{\mathbfit{X}}(t)&={\mathbfit{C}}\boldsymbol{\phi} (t),\quad {\mathbfit{X}}(t)=({\mathbfit{X}}_1(t),\ldots,{\mathbfit{X}}_n(t))^\top, \label{eqsecond}\\
 \mathbfit{C}&=\begin{pmatrix}
 c_{11}&\ldots&c_{1R}\\
 \vdots&\ddots&\vdots\\
 c_{n1}&\ldots&c_{nR}
 \end{pmatrix},\quad
 \boldsymbol{\phi}(t)=(\phi_1(t),\ldots,\phi_R(t))^\top.\notag
 \end{align}
For each curve ${\mathbfit{X}}_i$ we have access to a finite set of values $x_{i}(t_{1})\ldots,x_{i}(t_{S})$, where $0\le t_{1}<t_{2}<\cdots<t_{S}\le T$, $i=1,\ldots, n$.  The basis representation becomes ${\mathbfit{x}}_i=\boldsymbol{\Phi }{\mathbfit{c}}_i$, with ${\mathbfit{c}}_i$ the column formed with the coefficients in the $i$th row of ${\mathbfit{C}}$ and
\begin{equation}
{\mathbfit{x}}_i=\begin{pmatrix}
x_i(t_1)\\
\vdots\\
x_i(t_S)
\end{pmatrix},\quad 
\boldsymbol{\Phi }=\begin{pmatrix}
\phi_1(t_1) & \cdots & \phi_R(t_1)\\
\vdots & \ddots & \vdots\\
\phi_1(t_S) & \cdots & \phi_R(t_S)
\end{pmatrix}.
\end{equation}
Supposing that the curves are observed with noise, we use least square smoothing  to get the expansion for each curve \citep{RamsaySilverman:2006}:
$\hat {\mathbfit{c}}_i
=\boldsymbol{\Psi }{\mathbfit{x}}_i$, where
$\boldsymbol{\Psi }=\left(\boldsymbol{\Phi }^\top\boldsymbol{\Phi }\right)^{-1}
\boldsymbol{\Phi }^\top$

Suppose that for observation $i$,
\begin{equation}
{\mathbfit{x}}_i=
\begin{pmatrix}
{\mathbfit{x}}_i^{o_i}\\
{\mathbfit{x}}_i^{m_i}
\end{pmatrix},
\end{equation}
where ${\mathbfit{x}}_i^{o_i}\in\mathbb{R}^{o_i}$ denotes the observed entries and ${\mathbfit{x}}_i^{m_i}\in\mathbb{R}^{m_i}$ the missing entries. The dimensions $o_i$ and $m_i$ may differ for each observation, with $
o_i+m_i=S$.  We partition the matrix  $\boldsymbol{\Psi }\in\mathcal{M}_{R\times S}(\mathbb{R})$ according to the observed and
missing components, $\boldsymbol{\Psi }=\left(\boldsymbol{\Psi }^{o_i},\;\boldsymbol{\Psi }^{m_i}\right)$,
where $\boldsymbol{\Psi }^{o_i}\in\mathcal{M}_{R\times o_i}(\mathbb{R})$ and $\boldsymbol{\Psi }^{m_i}\in\mathcal{M}_{R\times m_i}(\mathbb{R})$. The column vector with the coefficients $\hat {\mathbfit{c}}_i=
\boldsymbol{\Psi }^{o_i}{\mathbfit{x}}_i^{o_i}+\boldsymbol{\Psi }^{m_i}{\mathbfit{x}}_i^{m_i}= {\mathbfit{c}}_{i,o}+ {\mathbfit{c}}_{i,m}$. Notice that $ {\mathbfit{c}}_{i,o}\in \mathbb{R}^R$ can  be computed from the observed measurements, whereas $\hat {\mathbfit{c}}_i \in \mathbb{R}^R$ and ${\mathbfit{c}}_{i,m}\in \mathbb{R}^R$ depend on the missing data and cannot be directly evaluated. We collect the observed and missing coefficients into the vector
\begin{equation*}
{\mathbfit{c}}_{f,i}
=
\begin{pmatrix}
{\mathbfit{c}}_i^{o}\\
{\mathbfit{c}}_i^{m}
\end{pmatrix}\in \mathbb{R}^{2R},
\end{equation*}
where ${\mathbfit{c}}_i^{o}={\mathbfit{c}}_{i,o}\in \mathbb{R}^R$ and ${\mathbfit{c}}_i^{m}=\hat {\mathbfit{c}}_i \in \mathbb{R}^R$. From \eqref{eqfirst}, \eqref{eqsecond} we get 
\begin{equation}
\begin{pmatrix}
&{\mathbfit{X}}_{1,o}(t)&{\mathbfit{X}}_{1}(t)\\
&\vdots&\vdots\\
&{\mathbfit{X}}_{n,o}(t)&{\mathbfit{X}}_{n}(t)
\end{pmatrix}
= {\mathbfit{C}}_f \cdot \boldsymbol{\phi}_f^T(t),\label{eqf3}
\end{equation}
 where
\begin{equation*}
\boldsymbol{\phi}_f(t) =
\begin{pmatrix}
\phi_1(t) & \cdots & \phi_R(t) & 0 & \cdots & 0 \\
0 & \cdots & 0 & \phi_1(t) & \cdots & \phi_R(t)
\end{pmatrix},\quad
 {\mathbfit{C}}_f=\left(\begin{array}{ccc|ccc}
c_{11}^{o} & \cdots & c_{1R}^{o} & c_{11}^{m} & \cdots & c_{1R}^{m} \\
\vdots & & \vdots & \vdots & & \vdots \\
c_{n1}^{o} & \cdots & c_{nR}^{o} & c_{n1}^{m} & \cdots & c_{nR}^{m}
\end{array}
\right)
\end{equation*}
 
We want to cluster the $n$ curves $\{{\mathbfit{x}}_1,\ldots,{\mathbfit{x}}_n\}$ in $K$ homogeneous groups. We define the latent variable ${{\mathbfit{Z}}_i}=(z_{i1},\ldots,z_{iK})^\top$ such that for $k=1,\ldots,K$
\begin{equation*}
z_{ik}
=
\begin{cases}
1, & \text{if } {\mathbfit{x}}_i \text{ belongs to cluster } k,\\
0, & \text{otherwise},
\end{cases}
\end{equation*}

We assume that for the $k$th cluster the stochastic process can be described in a subspace $\mathbb{E}^k[0,T]\subset L^2[0,T]$ with dimension $d_k\le 2R$ and spanned by the first $d_k$ elements of a group specific basis of functions $\{\boldsymbol\zeta_{kr}, r=1,\ldots, 2R\}$ that can be obtained using a multivariate functional principal component analysis (MFPCA). Using \eqref{eqf3}, the FPCA scores are obtained from applying a PCA to the coefficient matrix ${\mathbfit{C}_f}$, under the metric defined by the inner products of the initial basis functions: 
\begin{equation}
{\mathbfit{W}}=\int_0^T\boldsymbol{\phi}_f(t)^\top\boldsymbol{\phi}_f(t)d t\in \mathcal{M}_{2R}(\mathbb{R}).\label{eqf4} 
 \end{equation}
Let ${\mathbfit{Q}}_k=(q_{krl})_{r,l=1,\ldots,2R}$ be the orthogonal matrix containing the coefficients of the eigenfunctions expressed in the initial basis. We suppose that the first $d_k$ eigenfunctions contain the main information of the MFPCA of cluster $k$ and we partition the matrix 
${\mathbfit Q}_k=[{\mathbfit{U}}_k,{\mathbfit{V}}_k]$ such that ${\mathbfit{U}}_k\in \mathcal{M}_{2R\times d_k}(\mathbb{R})$, ${\mathbfit{V}}_k\in \mathcal{M}_{2R\times (2R- d_k)}(\mathbb{R})$ and we have
\begin{equation*}
{\mathbfit Q}_k^\top {\mathbfit Q}_k={\mathbfit I}_{2R},\quad {\mathbfit{U}}_k^\top {\mathbfit{U}}_k={\mathbfit I}_{d_k},\quad {\mathbfit{V}}_k^\top {\mathbfit{V}}_k={\mathbfit I}_{2R-d_k},\quad {\mathbfit{U}}_k^\top {\mathbfit{V}}_k=\mathbf{0}.
\end{equation*}

We can express the coefficients ${\mathbfit{c}}_{fi}$ in the $i$th row of the matrix ${\mathbfit{C}}_f$ in terms of the score ${\boldsymbol{\delta}}_i$ as
\begin{equation*}
{\mathbfit{c}}_{fi}={\bf{W}}^{-1/2}{\mathbfit{U}}_k\boldsymbol{\delta}_i+\boldsymbol{\epsilon}_i, 
\end{equation*}
where ${\mathbfit{W}}$ is the symmetric block-diagonal matrix given in \eqref{eqf4} and $\boldsymbol{\epsilon}_i$ is the noise. 
We use the probability density of MFPCA scores \citep{DelaigleHall:2010} as a proxy, and we assume that the distribution of the scores $\boldsymbol{\delta}_i$ is such that the coefficients ${\mathbfit{c}}_{fi}$,  $i=1,\ldots, n$ arise from a parametric mixture distribution
\begin{equation}
p({\mathbfit{c}}_{fi};\boldsymbol{\theta})=\sum_{k=1}^K\pi_k f_k({\mathbfit{c}}_{fi};\boldsymbol{\theta}_k), \quad \sum_{k=1}^K\pi_k=1, \label{dfun0}
\end{equation}
where $\pi_k\in [0,1]$ are the mixing proportions, $\boldsymbol{\theta}=\bigcup_{k=1}^K (\boldsymbol{\theta}_k \cup\{\pi_k\})$ is the set formed with the parameters, and $f_k({\mathbfit{c}}_{fi};\boldsymbol{\theta}_k)$ are the component densities. Here we consider mixtures of multivariate normal distributions, and we extend the FunHDDC \citep{SchmutzJacquesBouveyronChezeMartin:2020} method to functional data with missing observations.

For the model FLM[$a_{kj},b_k,{\mathbfit{Q}}_k,d_k$] (functional latent mixture) associated with the funHDDC method \citep{SchmutzJacquesBouveyronChezeMartin:2020}, we assume that independently for $i=1,\ldots, n$
 \begin{align*}
&{\mathbfit{c}}_{fi}\mid Z_{ik}=1 \sim N(\boldsymbol{\mu}_{fk},\boldsymbol{\Sigma}_{fk}),
\end{align*}
with
\begin{equation}
{\mathbfit{D}}_k = {\mathbfit{Q}}_k^T {\mathbfit{W}}^{1/2} \boldsymbol{\Sigma}_{fk} \left({\mathbfit{W}}^{1/2}\right)^\top {\mathbfit{Q}}_k
= \text{diag}(a_{k1}, \dots, a_{k,d_k}, b_k, \dots, b_k)
\end{equation}
Inverting the relation above gives $\boldsymbol{\Sigma}_{fk}$ and its inverse in terms of
${\mathbfit{Q}}_k$, ${\mathbfit{D}}_k$, and ${\mathbfit{W}}$:
\begin{align}
&\boldsymbol{\Sigma}_{fk} = {\mathbfit{W}}^{-1/2} {\mathbfit{Q}}_k {\mathbfit{D}}_k {\mathbfit{Q}}_k^T \left({\mathbfit{W}}^{-1/2}\right)^\top
\label{dis5}\\
&\boldsymbol{\Sigma}_{fk}^{-1} = \left({\mathbfit{W}}^{1/2}\right)^\top {\mathbfit{Q}}_k {\mathbfit{D}}_k^{-1} {\mathbfit{Q}}_k^T {\mathbfit{W}}^{1/2}
\label{idis5}
\end{align}
Thus $p({\mathbfit{c}}_{fi};\boldsymbol{\theta})$  is the density of a mixture of Gaussian distributions with $f_k({\bf{c}}_{fi};\boldsymbol{\theta}_k)=\phi({\mathbfit{c}}_{fi};\boldsymbol{\mu}_{fk},\boldsymbol{\Sigma}_{fk})$,
the density for normal distribution $N(\boldsymbol{\mu}_{fk},\boldsymbol{\Sigma}_{fk})$ 
\begin{equation}
\phi({\mathbfit{c}}_{fi};\boldsymbol{\mu}_{fk},\boldsymbol{\Sigma}_{fk})=(2\pi)^{-R}\mid \boldsymbol{\Sigma}_{fk}\mid ^{-1/2}\exp\left(-\frac{1}{2}\delta(\mathbfit{c}_{fi};\boldsymbol{\mu}_{fk},\boldsymbol{\Sigma}_{fk})\right).\label{densN}
\end{equation} 
Here  $\mid \boldsymbol{\Sigma}_{fk}\mid$ denotes the determinant of $\boldsymbol{\Sigma}_{fk}$, and
\begin{equation}
\delta(\mathbfit{c}_{fi};\boldsymbol{\mu}_{fk},\boldsymbol{\Sigma}_{fk})=({\mathbfit{c}}_{fi}-\boldsymbol{\mu}_{fk})^\top\boldsymbol{\Sigma}_{fk}^{-1}({\mathbfit{c}}_{fi}-\boldsymbol{\mu}_{fk})\label{delta1}
\end{equation}

We also have the parsimonious sub-models (\citealp{ BouveyronJacques:2011}, \citealp{SchmutzJacquesBouveyronChezeMartin:2020}):
\begin{itemize}
\item FLM[$a_{kj},b,{\mathbfit{Q}}_k,d_k$]: the parameters $b_k$ are common between the clusters
\item  FLM[$a_{k},b_k,{\mathbfit{Q}}_k,d_k$]: the first $d_k$ diagonal elements of $\mathbfit{D}_k$ are common within each class
\item  FLM[$a,b_k,{\mathbfit{Q}}_k,d_k$]: the first $d_k$ diagonal elements of $\mathbfit{D}_k$ are common within each class and between the clusters
\item FLM[$a_k,b,{\mathbfit{Q}}_k,d_k$]: the parameters $b_k$ are common between the clusters and  the first $d_k$ diagonal elements of $\mathbfit{D}_k$ are common within each class
\item FLM[$a,b,{\mathbfit{Q}}_k,d_k$]: the parameters $b_k$ are common between the clusters and  the first $d_k$ diagonal elements of $\mathbfit{D}_k$ are common within each class and between the clusters
\end{itemize}

We split $\boldsymbol{\mu}_{fk}$ and $\boldsymbol{\Sigma}_{fk}$ into two blocks corresponding to the observed and missing coefficients:
\begin{equation}
\boldsymbol{\mu}_{fk} =
\begin{pmatrix}
\boldsymbol{\mu}_k^{o} \\
\boldsymbol{\mu}_k^{m}
\end{pmatrix},
\qquad
\boldsymbol{\Sigma}_{fk} =
\begin{pmatrix}
\boldsymbol{\Sigma}_k^{oo} & \boldsymbol{\Sigma}_k^{om} \\
\boldsymbol{\Sigma}_k^{mo} & \boldsymbol{\Sigma}_k^{mm}
\end{pmatrix},\label{split1}
\end{equation}
where $\boldsymbol{\mu}_k^{m},\boldsymbol{\mu}_k^{o}\in \mathbb{R}^R$, $\boldsymbol{\Sigma}_k^{oo},\boldsymbol{\Sigma}_k^{om},\boldsymbol{\Sigma}_k^{mo}, \boldsymbol{\Sigma}_k^{mm}\in \mathcal{M}_{R}(\mathbb{R})$.
In the next section we present an EM algorithm to estimate the parameters of the FLM[$a_{kj},b_k,{\mathbfit{Q}}_k,d_k$] with missing data.
\section{Parameter estimation}
\label{sect3}
Model‑based clustering generally relies on the expectation–maximization (EM) algorithm for parameter estimation \citep{DempsterLairdRubin:1977}. The expectation (E) step computes the conditional expectation of the complete log‑likelihood based on the current parameter values, while the maximization (M) step updates these values by maximizing that expected complete log‑likelihood. Alternating between the E and M steps yields an iterative procedure that continues until convergence. We develop an EM algorithms to fit the FLM[$a_{kj},b_k,{\mathbfit{Q}}_k,d_k$]  model to incomplete functional data. 
\subsection{The FLM[$a_{kj},b_k,{\mathbfit{Q}}_k,d_k$] model with incomplete data}
\label{sectFLM}
The EM algorithm specific to the funHDDC family of models is presented in \cite{SchmutzJacquesBouveyronChezeMartin:2020}. The complete-data comprises the observed ${\mathbfit{c}}_{fi}^o$, the missing ${\mathbfit{c}}_{fi}^m$, and the latent group membership labels represented by the indicator variable $z_{ik}$, $i=1,\ldots, n$, $k=1,\ldots,K$.

 The complete-data likelihood is:
\begin{equation*}
L_c(\boldsymbol{\Theta}) = \prod_{i=1}^{N} \prod_{k=1}^{K}
\left[
\pi_k \left(\frac{1}{\sqrt{2\pi}}\right)^{2R} |\boldsymbol{\Sigma}_{fk}^{-1}|^{1/2}
\exp\left(-\frac{1}{2}
({\mathbfit{c}}_{fi} - \boldsymbol{\mu}_{fk})^\top \boldsymbol{\Sigma}_{fk}^{-1} ({\mathbfit{c}}_{fi} - \boldsymbol{\mu}_{fk})
\right)\right]^{z_{ik}}
\end{equation*}
 Using \eqref{dis5} and \eqref{idis5} the complete log-likelihood is given by
\begin{align*}
&\ell_c(\boldsymbol{\Theta}) =  nR\log (2\pi) + \sum_{i=1}^{N} \sum_{k=1}^{K} z_{ik} \log \pi_k \notag - \frac{1}{2} \sum_{i=1}^{N} \sum_{k=1}^{K} z_{ik} \log |\boldsymbol{\Sigma}_{fk}|\\
& - \frac{1}{2} \sum_{i=1}^{N} \sum_{k=1}^{K} z_{ik} \
\text{trace}\!\left(
({\mathbfit{c}}_{fi} - \boldsymbol\mu_{fk})^\top{\mathbfit{W}}^{1/2} {\mathbfit{Q}}_k {\mathbfit{D}}_k^{-1} {\mathbfit{Q}}_k^\top {\mathbfit{W}}^{1/2} ({\mathbfit{c}}_{fi} - \boldsymbol\mu_{fk})
\right)\\
&= nR\log (2\pi)+ \sum_{i=1}^{N}\sum_{k=1}^{K} z_{ik}\log \pi_k
- \frac{1}{2}\sum_{k=1}^{K} n_k \sum_{\ell=1}^{d_k} \log(a_{k\ell})
- \frac{1}{2}\sum_{k=1}^{K} n_k (2R - d_k)\log(b_k)
+ \frac{n}{2}\log(|{\mathbfit{W}}|)\\
&-\frac{1}{2}\sum_{k=1}^{K} n_k \left(
\sum_{\ell=1}^{d_k} \frac{{\mathbfit{q}}_{k\ell}^\top {\mathbfit{W}}^{1/2} {\mathbfit{C}}_k \left({\mathbfit{W}}^{1/2}\right)^\top {\mathbfit{q}}_{k\ell}}{a_{k\ell}}
+ \sum_{\ell=d_k+1}^{2R} \frac{{\mathbfit{q}}_{k\ell}^\top {\mathbfit{W}}^{1/2} {\mathbfit{C}}_k \left({\mathbfit{W}}^{1/2}\right)^\top {\mathbfit{q}}_{k\ell}}{b_k}
\right),
\end{align*}
where $n_k=\sum_{i=1}^{N} z_{ik}$,  ${\mathbfit{q}}_{k\ell}$ is the $\ell$th column of ${\mathbfit{Q}}_k$, and
\begin{align*}
{\mathbfit{C}}_k &= \frac{1}{n_k}\sum_{i=1}^{N} z_{ik}({\mathbfit{c}}_{fi} - \boldsymbol\mu_{fk})({\mathbfit{c}}_{fi} - \boldsymbol\mu_{fk})^\top\\
&= \frac{1}{n_k}\sum_{i=1}^{N} z_{ik}
\begin{pmatrix}
{\mathbfit{c}}_i^{o} {\mathbfit{c}}_i^{oT} - 2\boldsymbol\mu_k^{o}{\mathbfit{c}}_i^{oT} + \boldsymbol\mu_k^{o} \boldsymbol\mu_k^{oT}
&
{\mathbfit{c}}_i^{o} {\mathbfit{c}}_i^{mT} - {\mathbfit{c}}_i^{o}\boldsymbol \mu_k^{mT} - \boldsymbol\mu_k^{o} {\mathbfit{c}}_i^{mT} + \boldsymbol\mu_k^{o} \boldsymbol\mu_k^{mT}
\\
{\mathbfit{c}}_i^{m} {\mathbfit{c}}_i^{oT} - {\mathbfit{c}}_i^{m} \boldsymbol\mu_k^{oT} - \boldsymbol\mu_k^{m} {\mathbfit{c}}_i^{oT} + \boldsymbol\mu_k^{m} \boldsymbol\mu_k^{oT}
&
{\mathbfit{c}}_i^{m} {\mathbfit{c}}_i^{mT} - 2\boldsymbol\mu_k^{m} {\mathbfit{c}}_i^{mT} + \mu_k^{m} \boldsymbol\mu_k^{mT}
\end{pmatrix}.
\end{align*}

Taking conditional expectation we get 
\begin{align*}
 &Q_c(\boldsymbol\Theta) := E[\ell_c(\boldsymbol{\Theta}) \mid \mathbfit{c}_1^o,\ldots,\mathbfit{c}_n^o]=n R \log (2\pi)+ \sum_{k=1}^{K} \hat n_k \log(\pi_k)
- \frac{1}{2}\sum_{k=1}^{K} \hat n_k \sum_{\ell=1}^{d_k} \log(a_{k\ell})\\
&- \frac{1}{2}\sum_{k=1}^{K} \hat n_k (2R - d_k)\log(b_k)
+ \frac{n}{2}\log(|{\mathbfit{W}}|) \\
&-\frac{1}{2}\sum_{k=1}^{K} \hat n_k \left(
\sum_{\ell=1}^{d_k} \frac{{\mathbfit{q}}_{k\ell}^T {\mathbfit{W}}^{1/2} \hat {\mathbfit{C}}_k\left( {\mathbfit{W}}^{1/2} \right)^\top{\mathbfit{q}}_{k\ell}}{a_{k\ell}}
+ \sum_{\ell=d_k+1}^{2R} \frac{{\mathbfit{q}}_{k\ell}^T {\mathbfit{W}}^{1/2} \hat {\mathbfit{C}}_k \left({\mathbfit{W}}^{1/2} \right)^\top{\mathbfit{q}}_{k\ell}}{b_k}
\right),
\end{align*}
where
 \begin{align}
t_{ik} &= E\left(z_{ik} \mid {\mathbfit{c}}_1^o, \ldots, {\mathbfit{c}}_n^o\right),\quad \hat n_k = \sum_{i=1}^{n} t_{ik}\notag\\
\widetilde{ {\mathbfit{c}}_{ik}} &= E\left({\mathbfit{c}}_i^m \mid {\mathbfit{c}}_1^o, \ldots, {\mathbfit{c}}_n^o,\ z_{ik}=1\right) \notag\\
\widetilde{\widetilde{ {\mathbfit{c}}_{ik}}} &= E\left({\mathbfit{c}}_i^m {{\mathbfit{c}}_i^m}^T \mid {\mathbfit{c}}_1^o, \ldots, {\mathbfit{c}}_n^o,\ z_{ik}=1\right)\notag\\
 \hat {\mathbfit{C}}_k &= \frac{1}{\hat n_k} \sum_{i=1}^{n} t_{ik} \cdot
\begin{pmatrix}
({\mathbfit{c}}_i^o - \boldsymbol\mu_k^o)({\mathbfit{c}}_i^o - \boldsymbol\mu_k^o)^T & ({\mathbfit{c}}_i^o - \boldsymbol\mu_k^o)(\widetilde {\mathbfit{c}}_{ik} - \boldsymbol\mu_k^m)^T \\
(\widetilde {\mathbfit{c}}_{ik} - \boldsymbol\mu_k^m)({\mathbfit{c}}_i^o - \boldsymbol\mu_k^o)^T & (\widetilde {\mathbfit{c}}_{ik} - \boldsymbol\mu_k^m)(\widetilde {\mathbfit{c}}_{ik} - \boldsymbol\mu_k^m)^T + \widetilde{\widetilde{{\mathbfit{c}}_{ik}}}  - \widetilde {\mathbfit{c}}_{ik}\widetilde {\mathbfit{c}}_{ik}^T
\end{pmatrix}\label{Ck}
\end{align}
\subsubsection{The E-Step}
Following \cite{GhahramaniJordan:1994}, \cite{LinLiHo:2006} we calculate
\begin{align*}
t_{ik} &= \frac{\pi_k\, f_k\!\left({\mathbfit{c}}_i^o ;\hat{\boldsymbol \mu}_k^o, \hat{\boldsymbol \Sigma}_k^{oo}\right)}
{\sum_{\ell=1}^{G} \pi_\ell\, f_\ell\!\left({\mathbfit{c}}_i^o;\hat{\boldsymbol \mu}_\ell^o, \hat{\boldsymbol \Sigma}_\ell^{oo}\right)},\quad
f_\ell\!\left({\mathbfit{c}}_i^o ; \hat{\boldsymbol \mu}_\ell^o, \hat{\boldsymbol \Sigma}_\ell^{oo}\right) 
=\phi({\mathbfit{c}}_i^o;\hat{\boldsymbol \mu}_\ell^o, \hat{\boldsymbol \Sigma}_\ell^{oo}),\\
 &\widetilde{ \mathbfit{c}}_{ik} = \begin{cases}
&\hat{\boldsymbol \mu}_k^m + \hat{\boldsymbol \Sigma}_k^{mo}\left(\hat{\boldsymbol \Sigma}_k^{oo}\right)^{-1}\left(c_i^o - \hat{\boldsymbol \mu}_k^o\right)\text{ if } X_i \text{ has missing observations}\\
&\mathbfit{c}_i^o \text{ otherwise},
\end{cases} \\
 &\widetilde{\widetilde{\mathbfit{c}_{ik}}} =\begin{cases}&\hat{\boldsymbol \Sigma}_k^{mm} - \hat{\boldsymbol \Sigma}_k^{mo}\left(\hat{\boldsymbol \Sigma}_k^{oo}\right)^{-1}\hat{\boldsymbol \Sigma}_k^{om} + \tilde c_{ik}\tilde c_{ik}^T\text{ if } X_i \text{ has missing observations}\\
&\mathbfit{c}_i^o{\mathbfit{c}}_i^{o\top} \text{ otherwise}.
\end{cases} 
\end{align*}
Here we get the blocks $\hat{\boldsymbol \mu}_k^m$, $\hat{\boldsymbol \mu}_k^o$, $ \hat{\boldsymbol \Sigma}_k^{oo}$ , $\hat{\boldsymbol \Sigma}_k^{om}$, $\hat{\boldsymbol \Sigma}_k^{mo}$, $\hat{\boldsymbol \Sigma}_k^{mm}$ from $\hat{\boldsymbol\mu}_{fk}$ and $\hat {\boldsymbol \Sigma}_{fk}$ according to the decomposition \eqref{split1}.

We use the current values of the parameters to calculate the log-likelihood 
\begin{align*}
&\log (L)=\sum_{i=1}^n\log\left(\sum_{k=1}^K\pi_kf_k\!\left({\mathbfit{c}}_i^o ;\hat{\boldsymbol \mu}_k^o, \hat{\boldsymbol \Sigma}_k^{oo}\right)\right)
\end{align*}
\subsubsection{M-step}
Similarly with \cite{SchmutzJacquesBouveyronChezeMartin:2020},  maximization of $Q_c(\theta)$ gives the updated estimates of the parameters:
\begin{align*}
&\hat\pi_k = \frac{\hat n_k}{n}, \quad \hat n_k = \sum_{i=1}^{n} t_{ik},
\quad\hat{\boldsymbol\mu}_{fk} = \begin{pmatrix} \hat{\boldsymbol\mu}_k^o \\ \hat{\boldsymbol\mu}_k^m \end{pmatrix}
= \frac{1}{\hat n_k} \sum_{i=1}^{n} t_{ik} \begin{pmatrix} {\mathbfit{c}}_i^o \\ \widetilde{{\mathbfit{c}}_{ik}} \end{pmatrix}\\
\hat{\mathbfit{C}}_k &= \frac{1}{\hat n_k} \sum_{i=1}^{n} t_{ik} \cdot
\begin{pmatrix}
({\mathbfit{c}}_i^o - \hat{\boldsymbol\mu}_k^o)({\mathbfit{c}}_i^o - \hat{\boldsymbol\mu}_k^o)^T & ({\mathbfit{c}}_i^o - \hat{\boldsymbol\mu}_k^o)(\widetilde{{\mathbfit{c}}_{ik}} - \hat{\boldsymbol\mu}_k^m)^T \\
(\widetilde{{\mathbfit{c}}_{ik}} - \hat{\boldsymbol\mu}_k^m)({\mathbfit{c}}_i^o - \hat{\boldsymbol\mu}_k^o)^T & (\widetilde{{\mathbfit{c}}_{ik}} - \hat{\boldsymbol\mu}_k^m)(\widetilde{{\mathbfit{c}}_{ik}} - \hat{\boldsymbol\mu}_k^m)^T + \widetilde{\widetilde{{\mathbfit{c}}_{ik}}} - \widetilde{{\mathbfit{c}}_{ik}}\,\widetilde{{\mathbfit{c}}_{ik}}^T,
\end{pmatrix}
\end{align*}
\begin{itemize}
\item ${\mathbfit{q}}_{kj}$, $k=1,\ldots, K, j=1,\ldots, d_k$ are updated as the eigenfunctions associated with the $d_k$ largest  eigenvalues of $\mathbfit{W}^{1/2}\hat{\mathbfit{C}}_k\left(\mathbfit{W}^{1/2}\right)^\top$;
\item $a_{kj}$,  $k=1,\ldots, K, j=1,\ldots, d_k$ are updated by the $d_k$ largest  eigenvalues of $\mathbfit{W}^{1/2}\hat{\mathbfit{C}}_k\left(\mathbfit{W}^{1/2}\right)^\top$;
\item $b_k$, $k=1,\ldots, K$ are updated by
\begin{equation}
b_k=\frac{1}{R-d_k}\left(\text{trace}\left(\mathbfit{W}^{1/2}\hat{\mathbfit{C}}_k\left(\mathbfit{W}^{1/2}\right)^\top\right)-\sum_{j=1}^{d_k} a_{kj}\right)\label{b1}
\end{equation}
\item $\hat {\boldsymbol \Sigma}_{fk}$ is calculated using \eqref{dis5}.
\end{itemize}
For the simplified models we have:
\begin{itemize}
\item FLM[$a_{kj},b,{\mathbfit{Q}}_k,d_k,\nu_k$]: the estimator of $b$ is
\begin{equation}
b=\frac{\text{trace}\left(\sum_{k=1}^K\hat\pi_k\mathbfit{W}^{1/2}\hat{\mathbfit{C}}_k\left(\mathbfit{W}^{1/2}\right)^\top\right)-\sum_{k=1}^K\hat\pi_k\sum_{j=1}^{d_k} a_{kj}}{2R-\sum_{k=1}^K\hat\pi_k d_k}\label{b}
\end{equation}
\item  FLM[$a_{k},b_k,{\mathbfit{Q}}_k,d_k,\nu_k$]: the estimator of $a_k$ is
\begin{equation}
a_k=\frac{\sum_{j=1}^{d_k} a_{kj}}{d_k}\label{tak}
\end{equation}
 and the estimator of $b_k$ is given by \eqref{b1}.
\item  FLM[$a,b_k,{\mathbfit{Q}}_k,d_k,\nu_k$]: the estimator of $a$ is
\begin{equation}
a=\frac{\sum_{k=1}^K\hat\pi_k\sum_{j=1}^{d_k} a_{kj}}{\sum_{k=1}^K\hat\pi_k d_k}\label{ta}
\end{equation}
 and the estimator of $b_k$ is given by \eqref{b1}.
\item FLM[$a_k,b,{\mathbfit{Q}}_k,d_k,\nu_k$]: the estimator of $a_k$ is given by \eqref{tak} and the estimator of $b$ is given by \eqref{b}.
\item FLM[$a,b,{\mathbfit{Q}}_k,d_k,\nu_k$]:  the estimator of $a$ is given by \eqref{ta} and the estimator of $b$ is given by \eqref{b}.
\end{itemize}

\subsection{Implementation details}
To get the initial values for $t_{ik}$ we have implemented  an  initialization with the kmeans method  (available in the {\it{stats}} package in R) and an initialization with the k-POD method (available in the {\it{kpod}} package in R). The initial values for $\widetilde{c_{ik}}$ and $\widetilde{\widetilde{c_{ik}}}$ are give by 
\begin{align*}
&\widetilde{c_{ik}} = \begin{cases}
&\text{average of } c_i^o \text{ in } \text{cluster } k\text{ if } X_i \text{ has missing observations}\\
&\mathbfit{c}_i^o \text{ otherwise},
\end{cases}\\
&\widetilde{\widetilde{c_{ik}}} = \begin{cases}&\text{cov.\ matrix of } c_i^o \text{ in } \text{cluster } k \ + \ \widetilde{c_{ik}}\,\widetilde{c_{ik}}^T \text{ if } X_i \text{ has missing observations}\\
&\mathbfit{c}_i^o{\mathbfit{c}}_i^{o\top} \text{ otherwise}.
\end{cases} 
\end{align*}

To prevent the convergence of the EM algorithm to a local maximum, we execute the algorithm multiple times, with different initialization values for $t_{ik}$. Among the solutions obtained from the EM algorithm, we select the one with the largest value for the Bayesian Information Criterion (BIC; \citealp{Schwarz:1978}), defined as 
\begin{equation}
BIC=L^{(m_f)}-\frac{\tau}{2}\log N,\label{bicm}
\end{equation}
where  $N$ is the number of observations, $\tau$ is the overall number of the free parameters, $L^{(m_f)}$ is the maximum log-likelihood value, and $m_f$ is the last iteration of the algorithm before convergence. We also use BIC to select  the number of clusters $K$ and the parsimonious model. 

We select the group specific dimension $d_k$ through the Cattell scree-test with a given threshold $\epsilon$ \citep{BouveyronJacques:2011}. The BIC can be used to select the optimum threshold, too. 

To determine the clusters we use the maximum {\it{a posteriori}} (MAP) rule: an observation is assigned to the cluster $k\in\{1,\ldots, K\}$ with the largest $t_{ik}^{(m_f)}$. The EM algorithm stops after it reaches the maximum number of iterations, or when the difference $\mid L^{(m+2)}_{\infty}-L^{(m+1)}\mid<\epsilon_1$ \citep{McNicholasMurphyMcDaidFrost:2010}, where $L^{(m+1)}$ is the log-likelihood value at iteration $m+1$, and $L^{(m+2)}_{\infty}$ is the asymptotic estimate of log-likelihood  at iteration $m+2$ as defined in \cite{AndrewsMcNicholasSubedi:2011}. We choose the threshold $\epsilon_1=10^{-6}$ and 200 as maximum number of iterations.


\section{Applications}
\label{sect4}
\subsection{Simulated data}
\begin{figure}[h!]
    \centering
    \includegraphics[width=\linewidth]{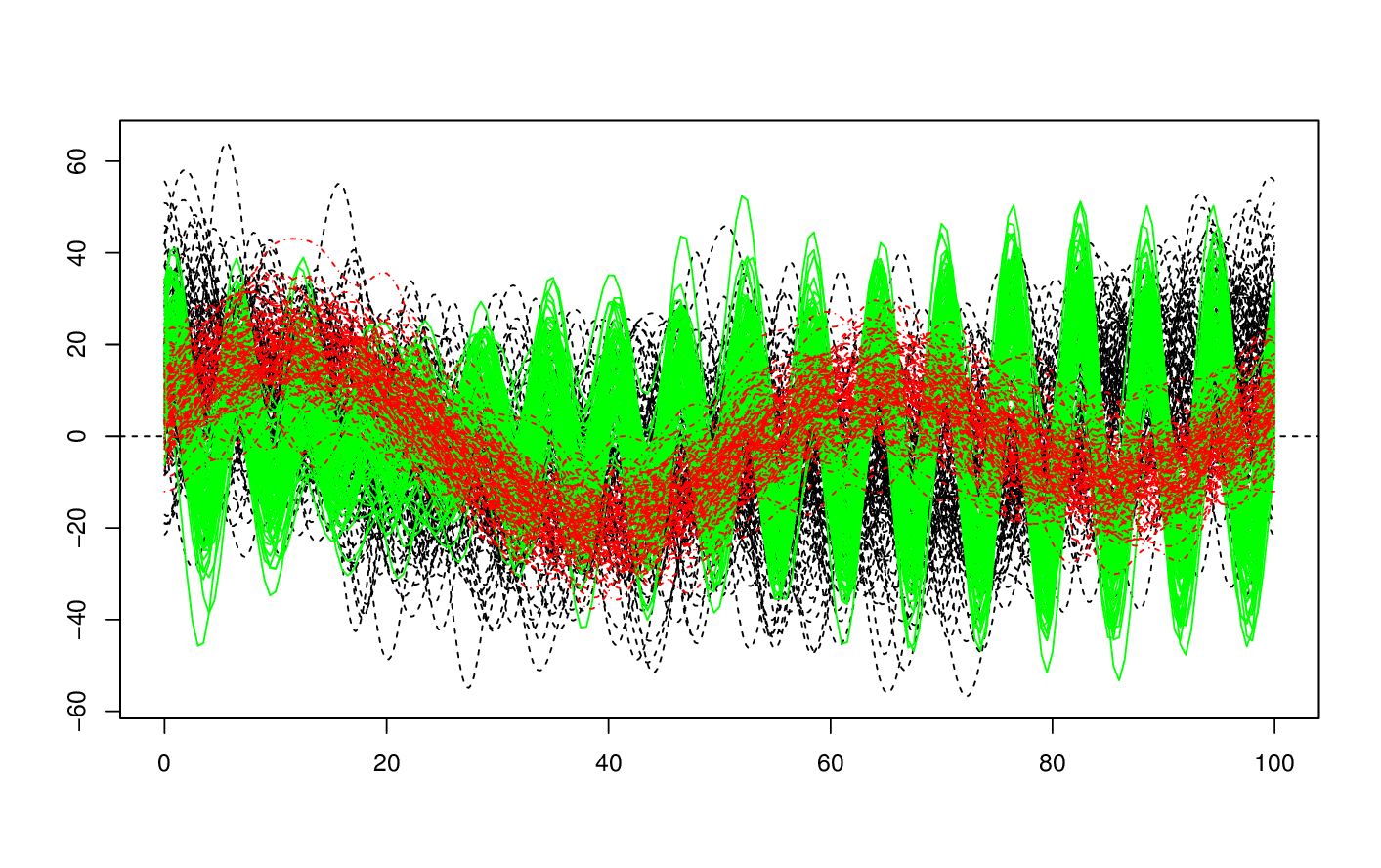}
    \caption{Simulated complete data: cluster 1 (red, -.), cluster 2 (green,-), cluster 3 (black, --)}
    \label{fig1}
\end{figure}

Similarly with \cite{AntonSmith:2024} we simulate 300 curves based on the model $FCLM[a_k,$ $b_k,{\bf{Q}}_k,d_k,\alpha_k,\eta_k]$. We consider $T=100$, and for each curve we have access to 100 values corresponding to $t_i=i$, $i=1,\ldots,100$. The number of clusters is fixed to $K=3$ and the mixing proportions are equal $\pi_1=\pi_2=\pi_3=1/3$. We consider the following values of the parameters
\begin{enumerate}
\item[] Group 1: $d=5$, $a=150$, $b=5$, $\mu=(1,0,50,100,0,\ldots,0)$
\item[] Group 2: $d=20$, $a=15$, $b=8$, $\mu=(0,0,80,0,40,2,0,\ldots,0)$
\item[] Group 3: $d=10$, $a=30$, $b=10$, $\mu=(0,\ldots,0,20,0,80,0,0,100)$,
\end{enumerate}
where $d$ is the intrinsic dimension of the subgroups, $\mu$ is the mean vector of size 70, $a$ gives the values of the $d$-first diagonal elements of $\mathbf{D}$, and $b$ the values of the last $70-d$ elements. To control the clusters overlapping we have adjusted the covariances by multiplying with 5, 50, 15 for groups 1, 2, 3 respectively. Curves as smoothed using 35 Fourier basis functions. A sample of these data is plotted in Fig. \ref{fig1}.

We compare the proposed method with k-POD  from the R package  {\it{kpod}} and a two-steps method FPCA-funHDDC for which we first estimate the missing values using the function FPCA from the R package {\it{fdapace}} and then we apply funHDDC. The number of clusters is fixed $K=3$ for all the methods. For the proposed method and for funHDDC  in the two steps method FPCA-funHDDC, we consider all six models, initialization with kmeans  with 20 repetitions, $\epsilon=0.2$ for the Cattell test and we use BIC to select the best result. We consider two different scenarios.

For the first scenario the missing data mechanism is  MCAR. We consider the data plotted in Fig. \ref{fig1} and we randomly delete 10\%,  20\%, 30\%, 40\%, or 50\% of the total number of observations while we maintain each curve to have at least one observed value. We consider 100 simulations for each percentage of missing data. The results  included in Table \ref{table1} show that the proposed method funHDDCMis and the two-steps method FPCA-funHDDC give comparable results and they outperform k-POD. 

For the second scenario the missing data mechanism is MAR. We randomly generate 20 different data sets, each of them including 300 curves as the ones plotted in Fig. \ref{fig1}. We use the {\it ampute()} function of the {\it mice} R package to introduce the missing values. Since each curve is discretised in 100 points, a pattern is  made from a 100-dimensional vector formed with a combination of 0 and 1, where 0 represent a missing value  on the corresponding position. The patterns are built using the MAR mechanism. We consider 9 different patterns in which the number of missing observations is $10, 20,\ldots, 90$, respectively. We then delete values of 10$\%$,  20$\%$, 30$\%$, 40$\%$, 50$\%$ of the 300 curves according to the 9 patterns, so
the number of missing values for a curve can be  $10, 20,  \ldots, 90$ according to the pattern applied. Thus for each of the 5 percentages of missingness we have 180 simulations (20 data sets, 9 missing patterns).

From the results reported in the second half of Table \ref{table1} we can see that again the proposed method and the two-steps method outperform k-POD, and the two-steps methods gives the best results. However, the two-steps method is the most expensive in terms of computational time. For the 180 simulations with 50$\%$ missingness, the average time for the k-POD method is 0.16 s (0.06), for the proposed method is 33.02s (14.48) , and for the two-steps method is 95.99s (94.71) where the standard deviations are given in the brackets. Similar results where obtained for the other percentages of missingness for the MAR and MCAR mechanisms. Thus, the proposed method offer a good compromise in terms of accuracy and computational time.
\begin{table}[!ht]
\centering
\setlength{\tabcolsep}{3pt}
\begin{tabular}{llccc}
\toprule
Scenario&missingness $\%$&
\multicolumn{3}{c}{Mean ARI (SD)}  \\
\cmidrule(lr){3-5}
 & & funHDDCMis  & FPCA-funHDDC& k-POD  \\
\midrule
 & 10\% &
0.983 (0.009) & 0.998(0.004) &0.888(0.166)
 \\
 & 20\% &
0.983 (0.009) & 0.998(0.004) &0.888(0.166)\\
 Scenario 1& 30\% &
0.993 (0.019)  & 0.998(0.003) & 0.883(0.164)  \\
MCAR& 40\% &
0.991(0.021)  & 0.998(0.004) & 0.882 (0.157)  \\
 & 50\% &
0.992 (0.019)  & 0.973(0.018) & 0.874(0.153)  \\
\addlinespace
 & 10\% &
0.957 (0.062) & 0.992(0.011) &0.896(0.12)
 \\
 & 20\% &
0.947 (0.09)  & 0.986(0.029) &0.840(0.177)\\
 Scenario 2& 30\% &
0.932 (0.131)  & 0.98(0.045) & 0.793(0.23)  \\
MAR& 40\% &
0.93(0.146)  & 0.97(0.073) & 0.749 (0.283)  \\
 & 50\% &
0.918 (0.178)  & 0.964(0.093) & 0.706(0.326)  \\
\bottomrule
\end{tabular}
\caption{Average ARI values (the standard deviation in parentheses) for various missingness $\%$ .}
\label{table1}
\end{table}
 
\subsection{Gene Expression Data}

\begin{figure}[H]
    \centering
    \includegraphics[width=0.75\linewidth]{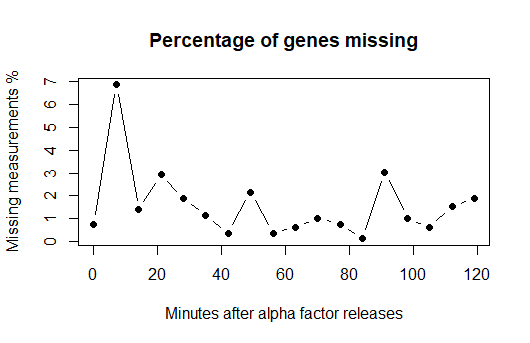}
    \caption{Percentage of gene expression missingness}
    \label{fig:gene_mis}
\end{figure}

In this section, we used the orf800 data set from the package yeastCC. These data is a subset from the original data set yeastCC which describes the temporary profile of the yeast Saccharomyces cerevisiae gene expression \citep{spellman:1998}. It contains 800 genes and each gene is represented by measurements of its gene expression along time.
\\
In this experiment, we used the alpha factor arrest. The measurements are done from 0 to 119 minutes in seven-minute intervals, for a total of 18 time points. We chose the genes that had less than 30\% missingness, so the matrix of data contains 789 genes and 18 time-points from alpha\_0 to alpha\_119. In Figure \ref{fig:gene_mis}, we can see that after 7 minutes the percentage of missingness is in the highest with almost 7\% of missingness. In contrast, between 56  and 84 minutes the missingness percentage is at the lowest. 

\begin{figure}[H]
    \centering
    \includegraphics[width=0.65\linewidth]{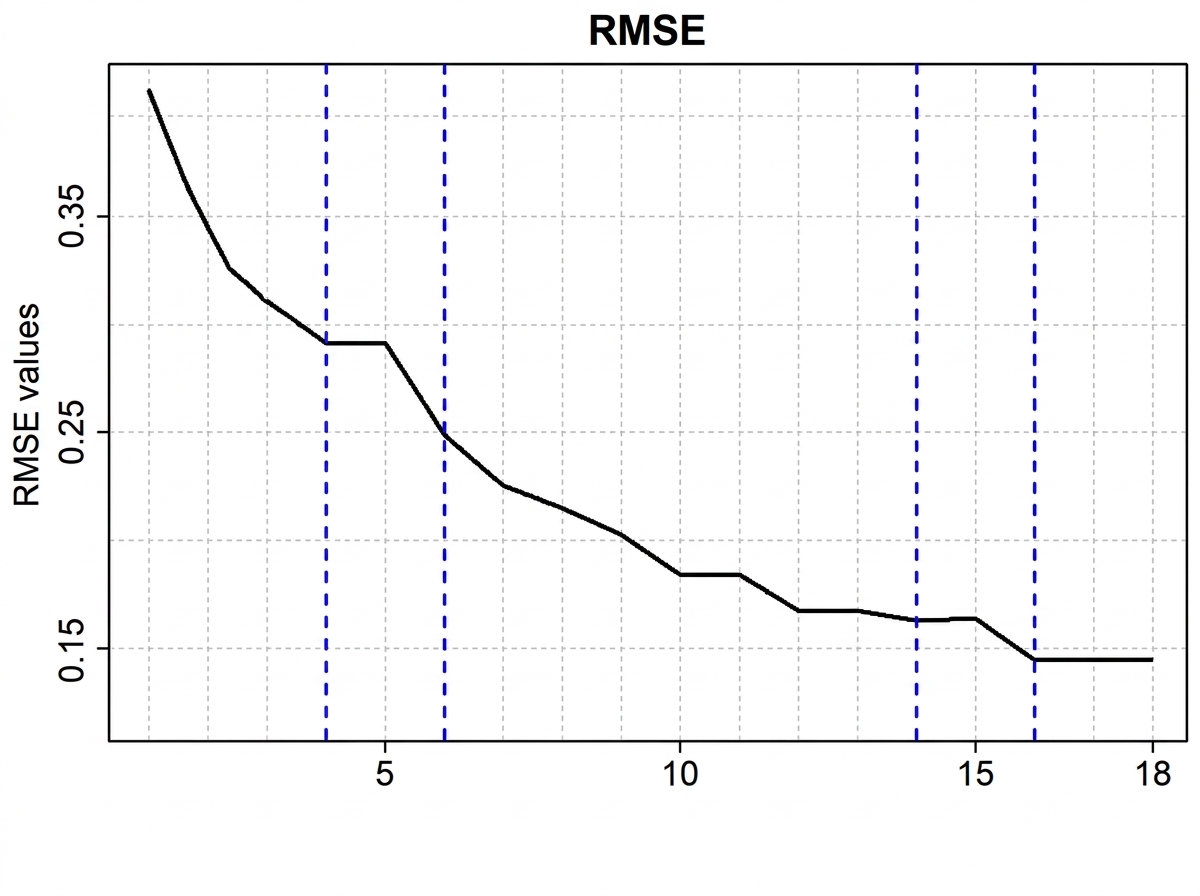}
    \caption{RMSE curve}
    \label{fig:gene_rmse}
\end{figure}

 To find the best number of Fourier basis functions, we represented the data through a functional basis and calculated the root mean squared error (RMSE) between the reconstructed and original data. We tried between 3 and 18 Fourier basis functions (see Figure \ref{fig:gene_rmse}). Considering the sharpest decrease of the RMSE, we choose a Fourier basis with dimension 5. 

To select the number of clusters and the best model we used the Bayesian Information Criterion (BIC). We considered all six models, $K$ from 3 to 7,  initialization with kmeans and k-POD, and $\epsilon\in\{0.05,0.1,0.2\}$ for the Cattell test.
\begin{table}[H]
\centering
\small
\setlength{\tabcolsep}{3.5pt}
\caption{Best model and threshold for each number of clusters $K$}
\label{tab:bic_results}
\resizebox{\textwidth}{!}{%
\begin{tabular}{c ccc ccc}
\toprule
& \multicolumn{3}{c}{k-means} & \multicolumn{3}{c}{k-POD} \\
\cmidrule(lr){2-4} \cmidrule(lr){5-7}
$K$ & Model & $\epsilon$ & BIC & Model & Thr. & BIC \\
\midrule
2 & ABkQkDk & 0.05 & $-$5\,492.70 & ABkQkDk & 0.05 & $-$5\,214.34 \\
3 & \textbf{AkBkQkDk} & \textbf{0.05}& \textbf{$-$4\,721.03} & \textbf{AkBQkDk} & \textbf{0.05} & \textbf{$-$4\,874.30}\\
4 & AkBkQkDk & 0.1 & $-$5\,856.99 & AkBkQkDk & 0.05 & $-$5\,040.45 \\
5 & AkBkQkDk & 0.05 & $-$5\,023.21 & AkBQkDk & 0.05 & $-$5\,629.71 \\
6 & AkBkQkDk & 0.05 & $-$5\,537.05 & AkBkQkDk & 0.05 & $-$5\,448.10 \\
7 & AkBkQkDk & 0.05 & $-$5\,739.99 & AkBkQkDk & 0.05 & $-$5\,628.58 \\
8 & AkBkQkDk & 0.05 & $-$6\,128.41 & AkBkQkDk & 0.1 & $-$6\,236.32 \\
\bottomrule
\end{tabular}%
}
\end{table}
As seen in Table \ref{tab:bic_results}, the largest BIC=-4721.029 for the configuration with $K=3$, $\epsilon=0.05$, initialization with kmeans and the model AkBkQkDk. The number of the genes in each cluster is presented in Table \ref{tab:genes_per_cluster_K3_thr005}, and we can see that cluster 1 has more than the half of the genes. 
\begin{table}[H]
\centering
\caption{Number of genes assigned to each cluster}
\label{tab:genes_per_cluster_K3_thr005}
\begin{tabular}{cc}
\hline
\textbf{Cluster} & \textbf{Number of genes} \\
\hline
1 & 473 \\
2 & 174 \\
3 & 142 \\
\hline
\textbf{Total} & \textbf{789} \\
\hline
\end{tabular}
\end{table}

\begin{figure}[H]
    \centering
    \includegraphics[width=0.75\linewidth]{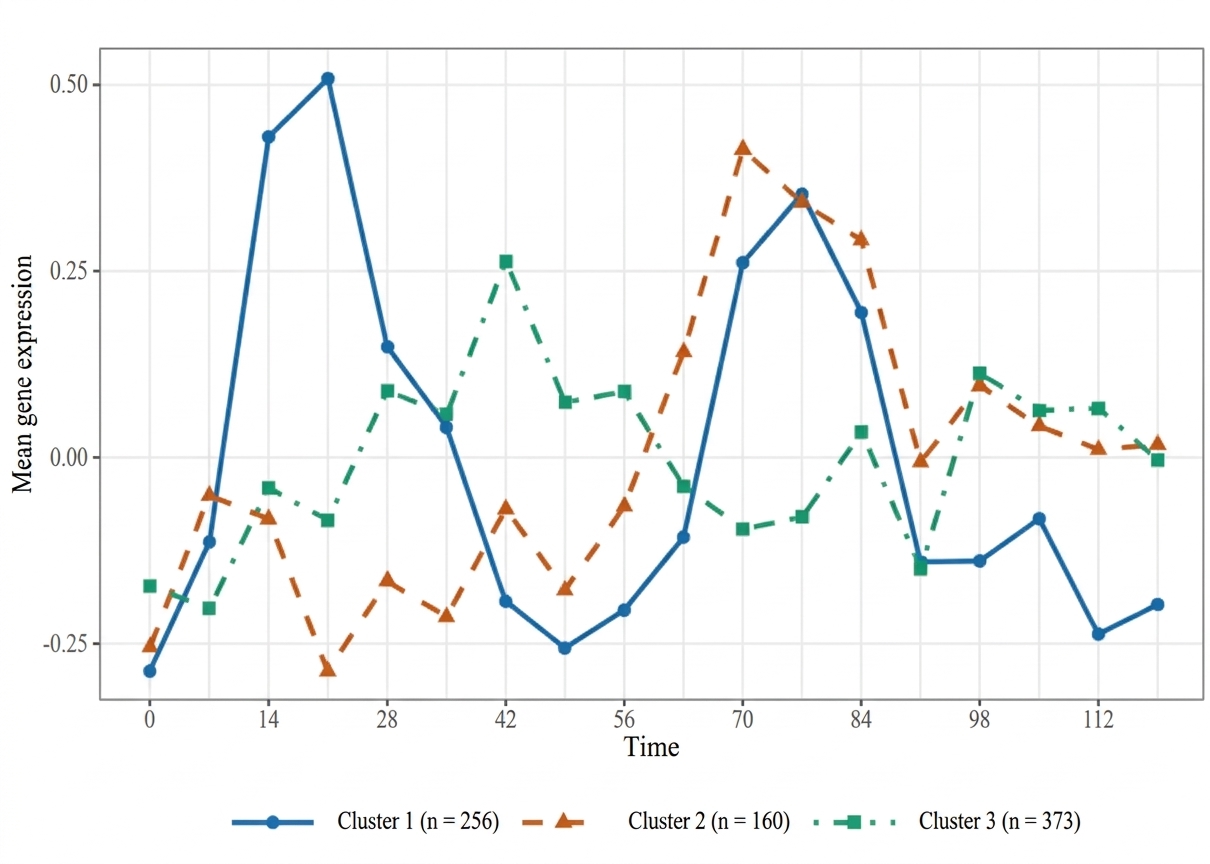}
    \caption{Gene Data mean curve by cluster}
    \label{fig:gene_mean}
\end{figure}

Figure \ref{fig:gene_mean} shows three mean curves that represent the average behaviour of the curves in each cluster. Cluster 1 reaches the maximum value of gene expression within the clusters. It has its highest increase of gene expression between time 7 and 21, this means that the genes in this cluster were more active producing more RNA-m or proteins in this time lapse.  In contrast, between time 42 and 63, the values of gene expression are negative, meaning that genes in cluster 1 tend to under-express in this period of time.  In addition, the mean curve ends with negative values of gene expression showing that the trend in cluster 1 is that the genes end the experiment under-expressed. Cluster 2 reaches the lowest value of gene expression within the clusters. In cluster 2, the genes tend to spend almost the first half of the experiment under-expressed showing negative values of gene expression until time 56. Cluster 2 mean curve reaches its highest point at time 70 and ends with values near 0. Cluster 3 mean curve fluctuate more between negative and positive values than the other clusters, indicating that genes in cluster 3 tend to have more volatility in their gene expression.

\begin{figure}[H]
    \centering
    \includegraphics[width=0.9\linewidth]{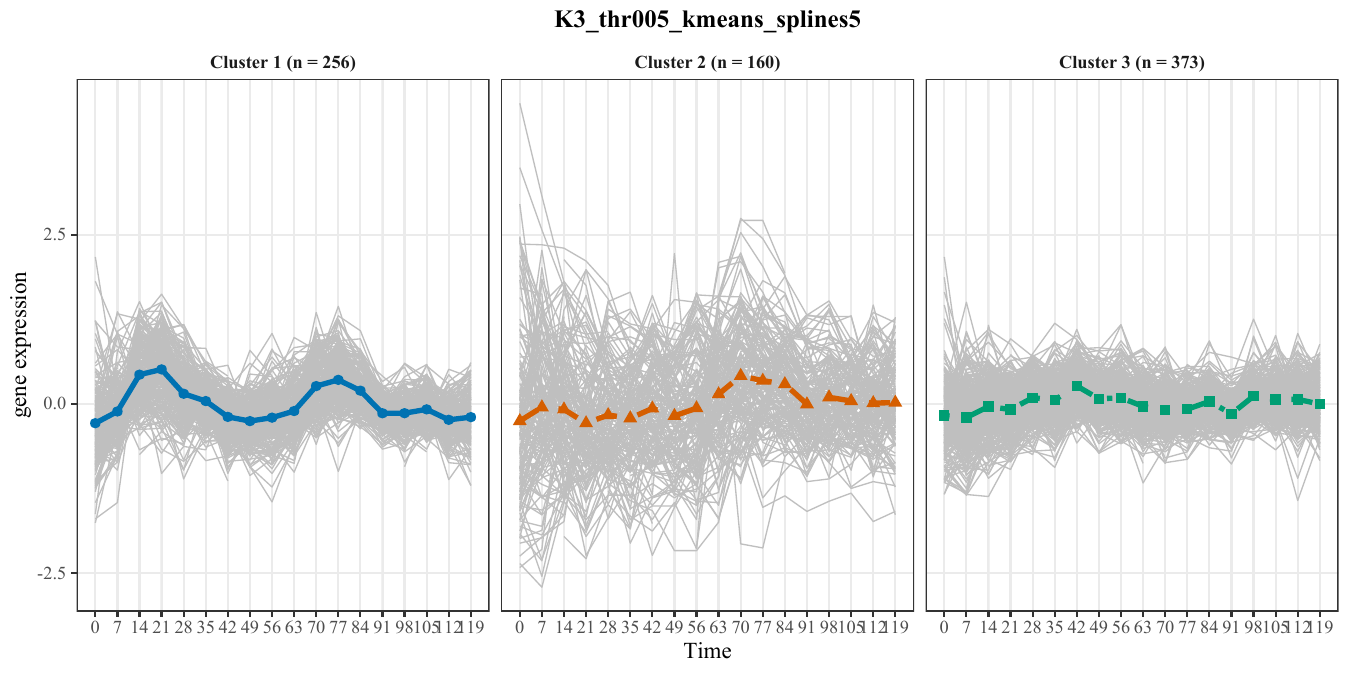}
    \caption{Individual gene profiles by cluster}
    \label{fig:gene_panel}
\end{figure}

Figure \ref{fig:gene_panel} shows that the variability of the genes differs across clusters. Cluster 2 has the highest variability of gene expression throughout time with a wide dispersion of the gene curves around the mean curve. In contrast cluster 3 has the lowest variability of gene expression throughout time as the gene curves are closer to the mean curve. For cluster 1  the gene curves are more variable at the beginning of the measurements. 

From the results presented  Table \ref{tab:tmc_summary} we can see that a total of  91 (approximately 11\%) genes have a maximum a posteriori (MAP) classification probability below 0.7. The largest cluster, cluster 1,  has the highest mean MAP= 0.9283, and 368 genes (almost the 80\% )  in this cluster have a MAP above 90\%. 
\begin{table}[htbp]
\centering
\caption{Summary of maximum a posterior probabilities (MAP) by cluster}
\label{tab:tmc_summary}
\resizebox{\textwidth}{!}{%
\begin{tabular}{cccccccc}
\hline
Cluster & Number of genes & Mean MAP & Std. dev. &
Minimum & Maximum &
$N(\mathrm{MAP} \geq 0.90)$  &
$N(\mathrm{MAP} < 0.70)$ \\
\hline
1 & 473 & 0.9283 & 0.1146 & 0.4712 & 0.9974 & 368  & 35 \\
2 & 174 & 0.9090 & 0.1570 & 0.3777 & 1.0000 & 132 & 27 \\
3 & 142 & 0.8642 & 0.1670 & 0.4297 & 0.9969 & 88  & 29 \\
\hline
Total & 789 & -- & -- & -- & -- & 588  & 91 \\
\hline
\end{tabular}%
}
\end{table}

\subsection{Canadian Weather Data}

\begin{figure}[H]
    \centering
    \includegraphics[width=1\linewidth]{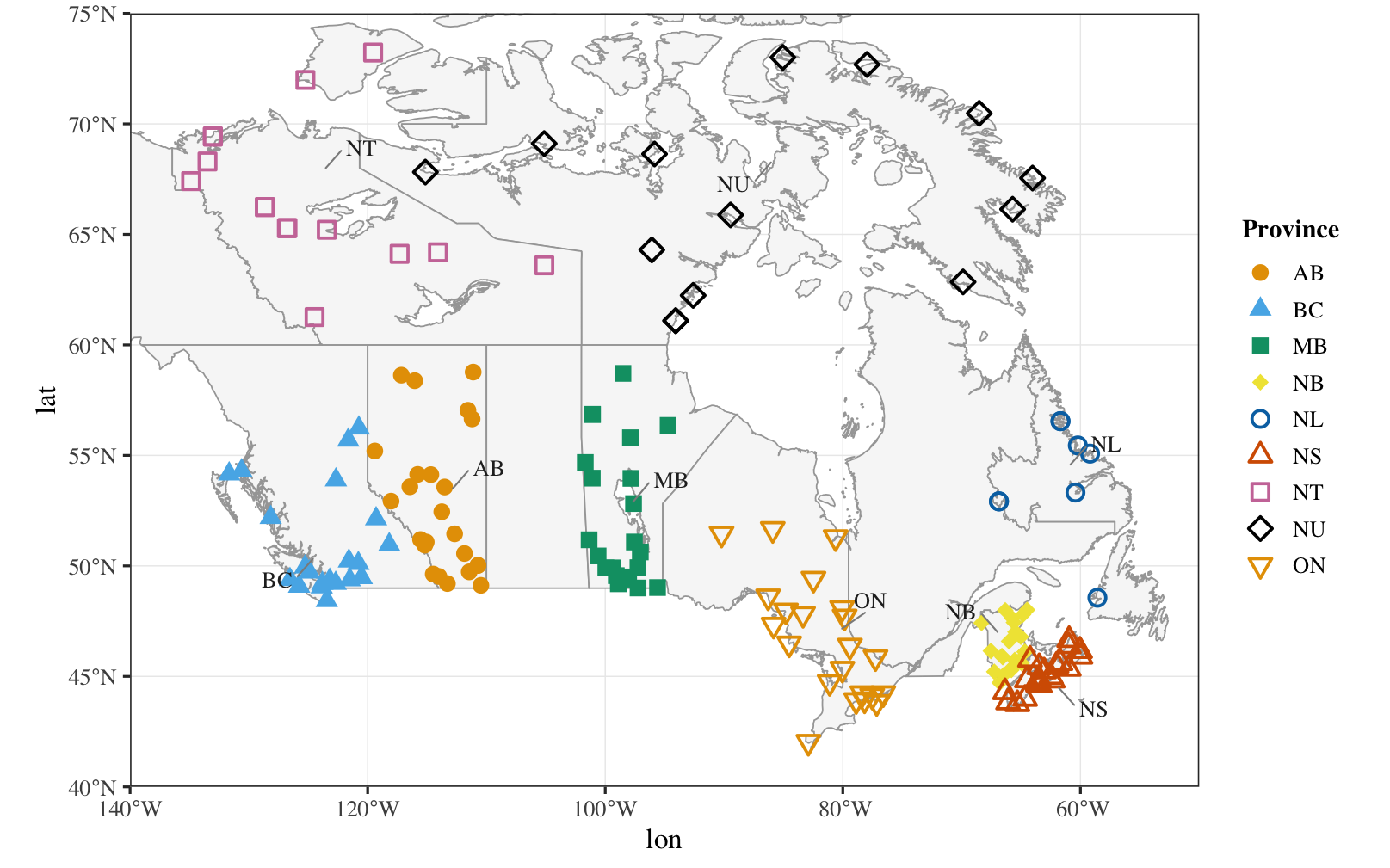}
    \caption{Weather stations by province}
    \label{fig:weather_map_stations}
\end{figure}

In this section, we used hourly temperature data from weather stations across Canada, obtained from \url{https://climate.weather.gc.ca/climate_data/}. Each curve corresponds to one station and is represented by 24 hourly temperature measurements, from h00:00 to h23:00 (local standard time), recorded on December 31, 2025.
\\
The original data set contains 199 curves. We discarded the curves with more than 13 missing values out of 24, which removed 23 curves. The final data matrix contains 176 curves, one per station, from 9 provinces and territories. As seen in Figure \ref{fig:weather_map_stations}, the stations cover from the south of Ontario to the Arctic.
 
After filtering, the data set has 108 missing values out of 4224 (2.56\%). Only 11 curves (6.25\%) have at least one missing value, and the remaining 165 curves are complete. Among the curves with missing values, the mean number of missing values is 9.82, and the maximum is 13. Table \ref{tab:weather_prov} shows that the missingness is concentrated in a few provinces: Northwest Territories has the highest number of missing values (33 in 3 curves), followed by British Columbia (26 in 2 curves). In contrast, Alberta and Nova Scotia have no missing values.
 
\begin{table}[H]
\centering
\caption{Stations and missing values by province or territory}
\label{tab:weather_prov}
\begin{tabular}{lccc}
\hline
\textbf{Province} & \textbf{Stations} & \textbf{Curves with missing} & \textbf{Missing values} \\
\hline
AB & 24 & 0 & 0 \\
NS & 23 & 0 & 0 \\
BC & 22 & 2 & 26 \\
MB & 22 & 1 & 8 \\
NB & 22 & 1 & 5 \\
ON & 22 & 1 & 13 \\
NU & 17 & 1 & 8 \\
NT & 16 & 3 & 33 \\
NL & 8  & 2 & 15 \\
\hline
\textbf{Total} & \textbf{176} & \textbf{11} & \textbf{108} \\
\hline
\end{tabular}
\end{table}
  
\begin{figure}[H]
    \centering
    \includegraphics[width=1\linewidth]{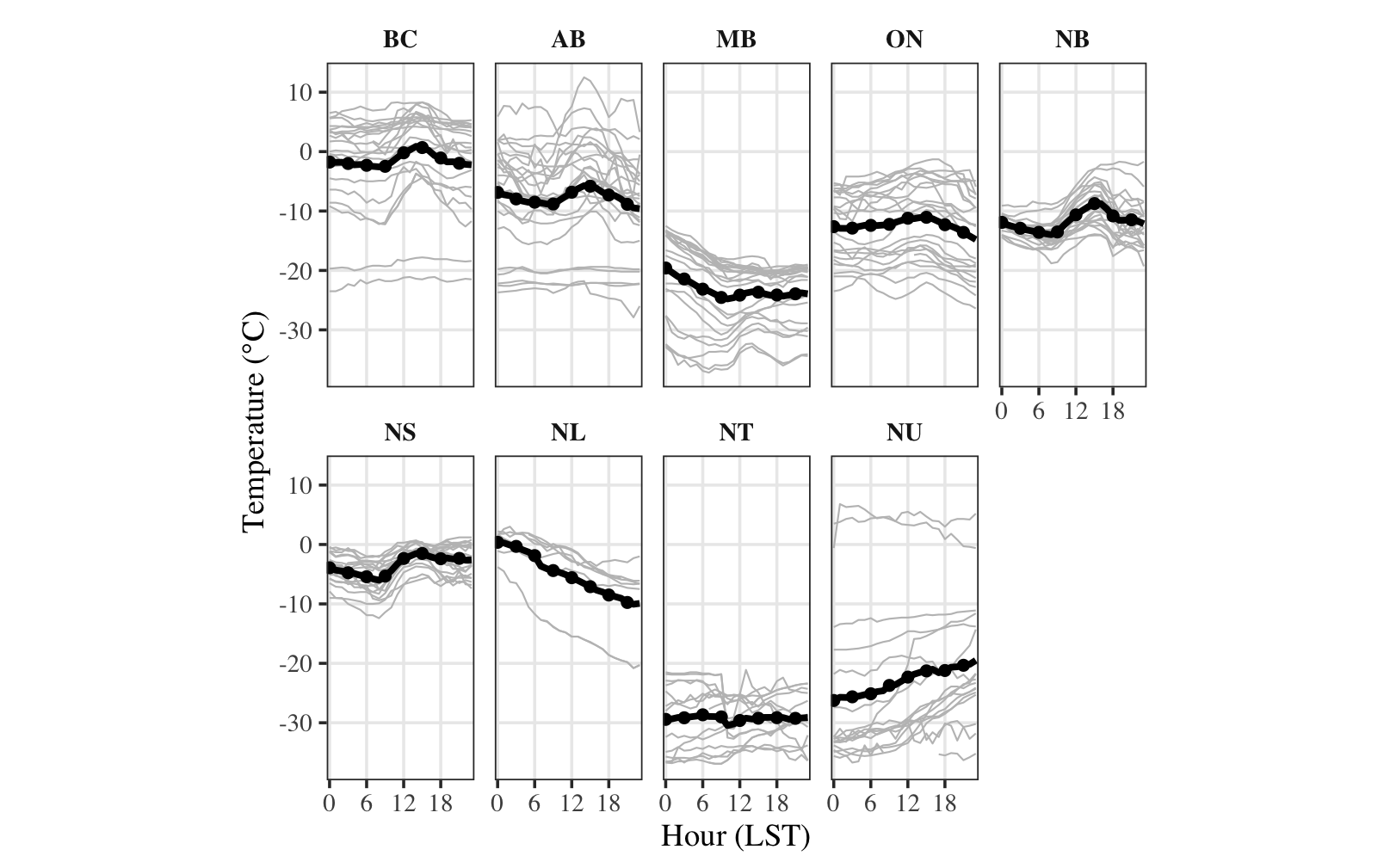}
    \caption{Hourly temperature curves by province on December 31, 2025. The black line is the mean curve of each province.}
    \label{fig:weather_original}
\end{figure}

Figure \ref{fig:weather_original} shows the original temperature curves by province. The temperatures range from approximately $-37$°C to $12$°C, and there are clear differences between provinces. The stations in British Columbia and Nova Scotia have the highest temperatures, with mean curves close to 0°C, whereas the stations in Northwest Territories and Nunavut have the lowest temperatures, with mean curves between $-30$°C and $-20$°C. The shape of the curves also differs: in British Columbia, Alberta, New Brunswick and Nova Scotia the temperature increases during the day and reaches its maximum around h15:00, while in Newfoundland and Labrador and Manitoba the temperature decreases throughout the day, and in Nunavut it increases. Within some provinces, such as Alberta, Manitoba, Ontario and Nunavut, the curves are very dispersed.
 
\begin{figure}[H]
    \centering
    \includegraphics[width=0.75\linewidth]{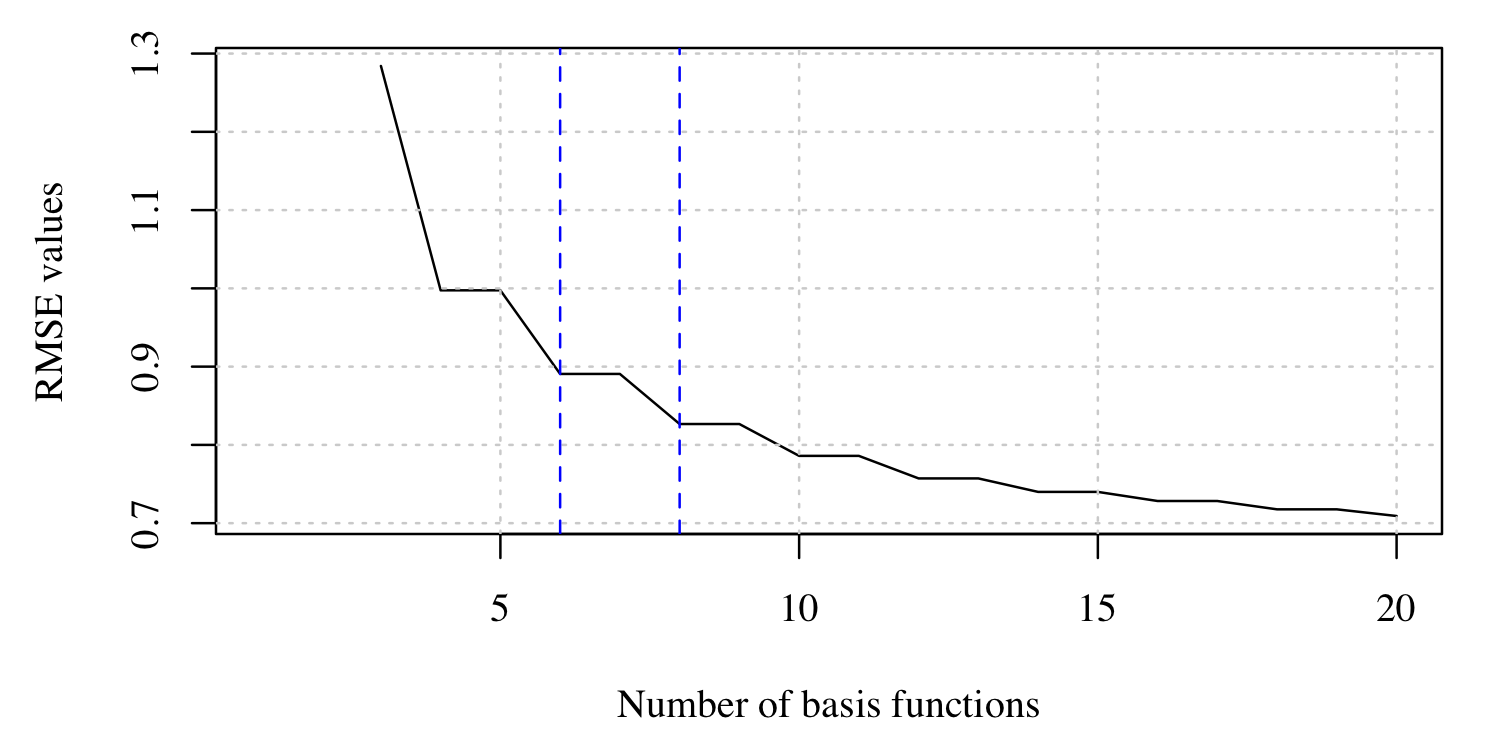}
    \caption{RMSE curve for the weather data}
    \label{fig:weather_rmse}
\end{figure}

 
Another important aspect before running the experiment was the choice of the functional basis and the number of basis functions. We represented the data through a B-spline basis with between 3 and 20 basis functions and calculated the RMSE between the reconstructed and original data. As seen in Figure \ref{fig:weather_rmse}, the RMSE decreases quickly from 1.28 with 3 basis functions to 0.89 with 6 basis functions, and after 8 basis functions it decreases slowly until it reaches 0.71 with 20 basis functions. Based on these results, we chose a B-spline basis with 7 basis functions, which is in the region where the RMSE has a sharp decline. 
 
We iterated over different models, thresholds $\epsilon \in\{0.05, 0.10, 0.20\}$, numbers of clusters $K$ from 2 to 8, and initialization with k-means and k-POD. To select the best model we used BIC. Table \ref{tab:best_per_K_ns7} shows the best model and threshold for each $K$.
\begin{table}[H]
\centering
\small
\setlength{\tabcolsep}{3.5pt}
\caption{Best model and threshold for each number of clusters $K$ (B-splines, $n_{\text{splines}} = 7$)}
\label{tab:best_per_K_ns7}
\resizebox{\textwidth}{!}{%
\begin{tabular}{c ccc ccc}
\toprule
& \multicolumn{3}{c}{k-means} & \multicolumn{3}{c}{k-POD} \\
\cmidrule(lr){2-4} \cmidrule(lr){5-7}
$K$ & Model & $\epsilon$ & BIC & Model & Thr. & BIC \\
\midrule
2 & AkjBQkDk & 0.10/0.20 & $-$10\,465.70 & AkjBQkDk & 0.05/0.10/0.20 & $-$10\,781.42 \\
3 & AkjBQkDk & 0.20 & $-$10\,028.59 & AkjBkQkDk & 0.10 & $-$10\,209.29 \\
4 & AkjBQkDk & 0.05 & $-$10\,097.83 & \textbf{AkjBQkDk} & \textbf{0.05} & \textbf{$-$9\,982.41} \\
5 & \textbf{AkjBQkDk} & \textbf{0.20} & \textbf{$-$9\,820.95} & ABQkDk & 0.10 & $-$10\,116.28 \\
6 & ABkQkDk & 0.20 & $-$10\,113.51 & AkjBQkDk & 0.20 & $-$10\,104.65 \\
7 & AkjBQkDk & 0.20 & $-$10\,143.02 & AkjBQkDk & 0.20 & $-$10\,056.02 \\
8 & ABQkDk & 0.20 & $-$10\,239.68 & ABQkDk & 0.20 & $-$10\,101.88 \\
\bottomrule
\end{tabular}%
}
\vspace{2pt}
{\footnotesize For each $K$, the model and threshold $\epsilon$ with the highest BIC across thresholds 0.05, 0.10 and 0.20. Bold: best $K$ within each initialization. Several thresholds: same model and BIC under each.}
\end{table}
 
As seen in Table \ref{tab:best_per_K_ns7}, the best configuration is for $K=5$, $\epsilon=0.2$, initialization with k-means, and the model AkjBQkDk.
This configuration had a BIC of $-$9820.95, which is the highest value among all configurations in the experiment. With k-POD initialization, the best configuration is $K = 4$ with a BIC of $-$9982.41.
 
The distribution of the stations within the clusters and provinces is presented in Table \ref{tab:weather_per_cluster}. Cluster 1 is the largest with 49 stations, mainly from Nova Scotia (19) and British Columbia (14), while cluster 2 is the smallest with 16 stations, half of them from New Brunswick. Cluster 3 groups most of the stations from Manitoba (13) and Ontario (9), and cluster 4 groups the stations from the north: Northwest Territories (13), Nunavut (10) and Manitoba (9). Cluster 5 has stations from multiple provinces: Alberta (10), New Brunswick (10), Ontario (6), Newfoundland and Labrador (5), British Columbia (5) and Nova Scotia (4).
\begin{table}[H]
\centering
\small
\setlength{\tabcolsep}{5pt}
\caption{Distribution of stations across clusters by province ($K = 5$)}
\label{tab:weather_per_cluster}
\begin{tabular}{lccccccccc|c}
\toprule
 & \multicolumn{9}{c}{Province} & \\
\cmidrule(lr){2-10}
Cluster & AB & BC & MB & NB & NL & NS & NT & NU & ON & Total \\
\midrule
1 & 8 & \textbf{14} & 0 & 2 & 0 & \textbf{19} & 0 & 2 & 4 & 49 \\
2 & 1 & 1 & 0 & 8 & 0 & 0 & 0 & 3 & 3 & 16 \\
3 & 5 & 2 & \textbf{13} & 2 & 3 & 0 & 3 & 2 & \textbf{9} & 39 \\
4 & 0 & 0 & 9 & 0 & 0 & 0 & \textbf{13} & \textbf{10} & 0 & 32 \\
5 & \textbf{10} & 5 & 0 & \textbf{10} & \textbf{5} & 4 & 0 & 0 & 6 & 40 \\
\midrule
Total & 24 & 22 & 22 & 22 & 8 & 23 & 16 & 17 & 22 & 176 \\
\bottomrule
\end{tabular}
\vspace{2pt}
{\footnotesize AB: Alberta; BC: British Columbia; MB: Manitoba; NB: New Brunswick; NL: Newfoundland and Labrador; NS: Nova Scotia; NT: Northwest Territories; NU: Nunavut; ON: Ontario.}
\end{table}
 
\begin{figure}[H]
    \centering
    \includegraphics[width=1\linewidth]{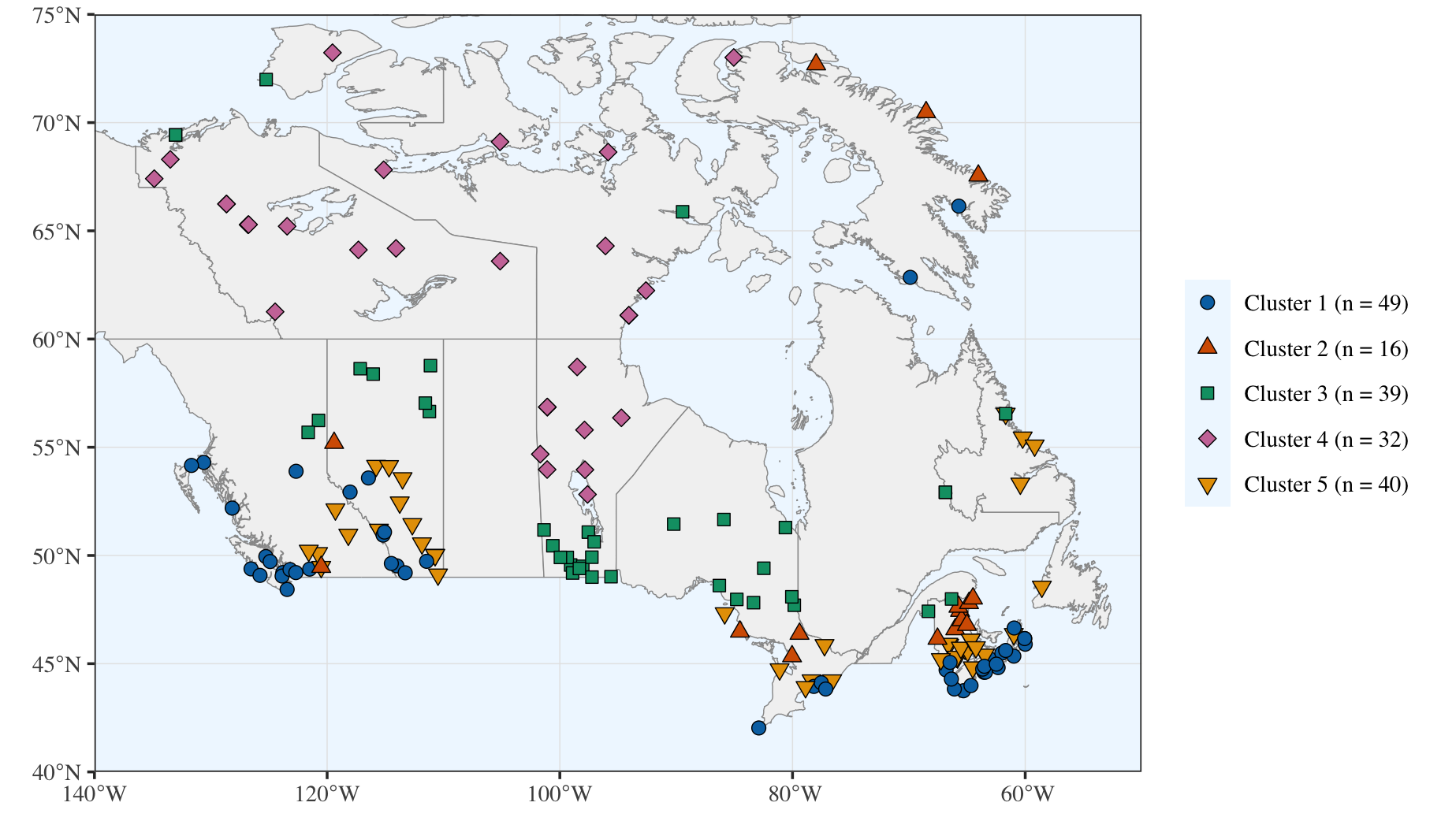}
    \caption{Weather stations by cluster}
    \label{fig:weather_map_clusters}
\end{figure}

Figure \ref{fig:weather_map_clusters} shows the location of the stations colored by cluster. The clusters follow a clear geographic pattern related to latitude and to the distance to the coast. Cluster 1 is located mainly on the coasts: the south of British Columbia and Vancouver Island, the south of Nova Scotia and the south of Ontario. Cluster 4 is located in the north, in the Northwest Territories, Nunavut and the north of Manitoba. Cluster 3 is located in the interior of the country, in the south of Manitoba, the north of Ontario and the north of Alberta. Clusters 2 and 5 are located mostly in the south, between the coastal and the interior stations, for example in the interior of British Columbia and Alberta, and in New Brunswick.
 
\begin{figure}[H]
    \centering
    \includegraphics[width=0.9\linewidth]{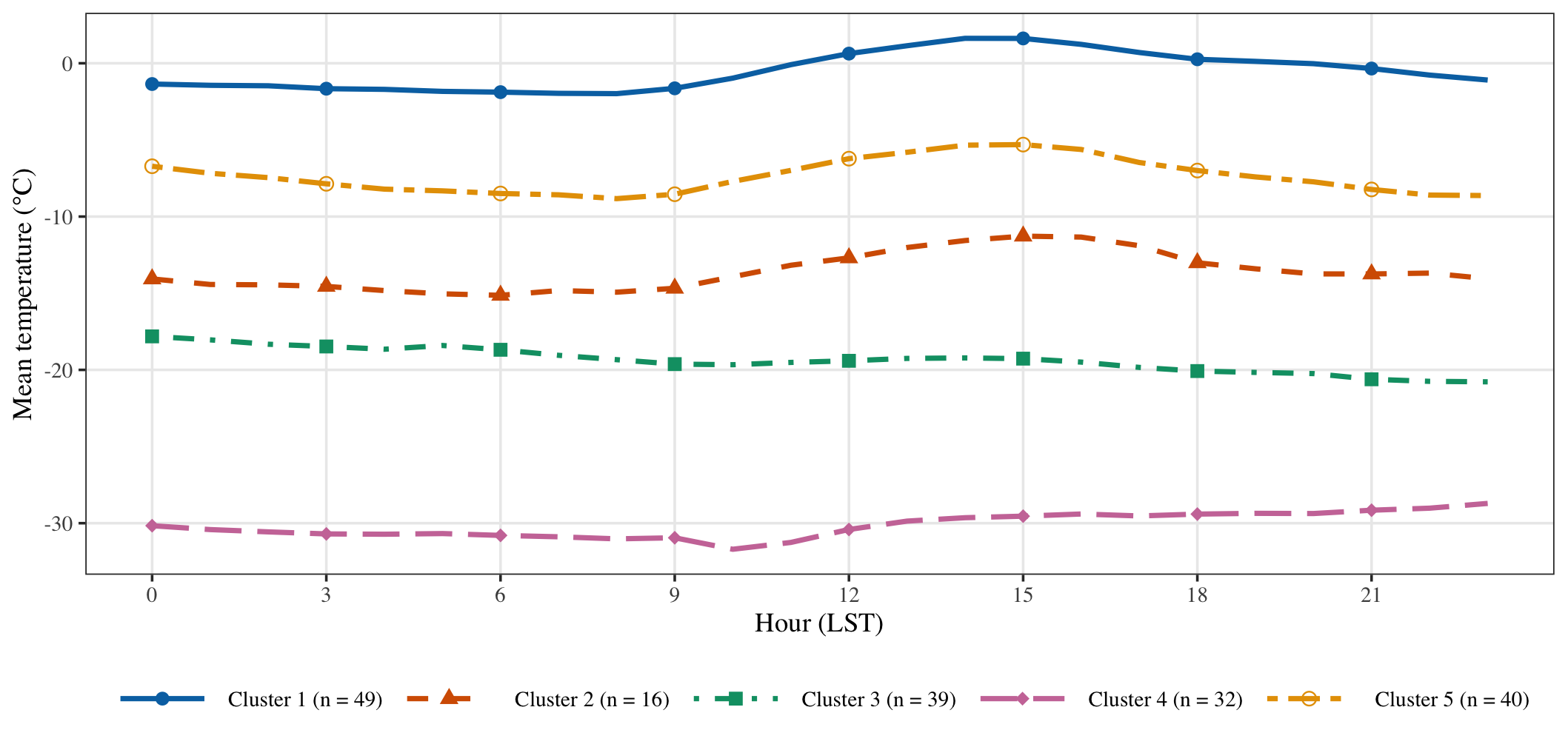}
    \caption{Weather data mean curve by cluster}
    \label{fig:weather_mean}
\end{figure}

Figure \ref{fig:weather_mean} shows the 5 mean curves that represent the average behaviour of the temperature in each cluster. As observed, the clusters are mainly ordered by their level of temperature. Cluster 1 has the highest temperatures, with values between $-2$°C and $2$°C. Its temperature decreases slightly during the night, increases after h09:00 and reaches its maximum around h15:00, which means that the stations in this cluster have a clear daily cycle. Clusters 5 and 2 have a similar shape to cluster 1, with a minimum in the morning and a maximum around h15:00, but with lower temperatures: between $-9$°C and $-5$°C for cluster 5, and between $-15$°C and $-11$°C for cluster 2.

However, clusters 3 and 4 do not show a daily cycle. Cluster 3 mean curve decreases throughout the day, from around $-18$°C at h00:00 to around $-21$°C at h23:00. Cluster 4 has the lowest temperatures, around $-30$°C, with its minimum around h10:00 and a slight increase until the end of the day. The absence of a daily cycle in these clusters is consistent with the location of many of their stations in high latitudes, where on December 31 there are few or no hours of sunlight. Since the data corresponds to a single day, these curves reflect the weather conditions of December 31, 2025, rather than the typical climate of each region.
 
\begin{figure}[H]
    \centering
    \includegraphics[width=1\linewidth]{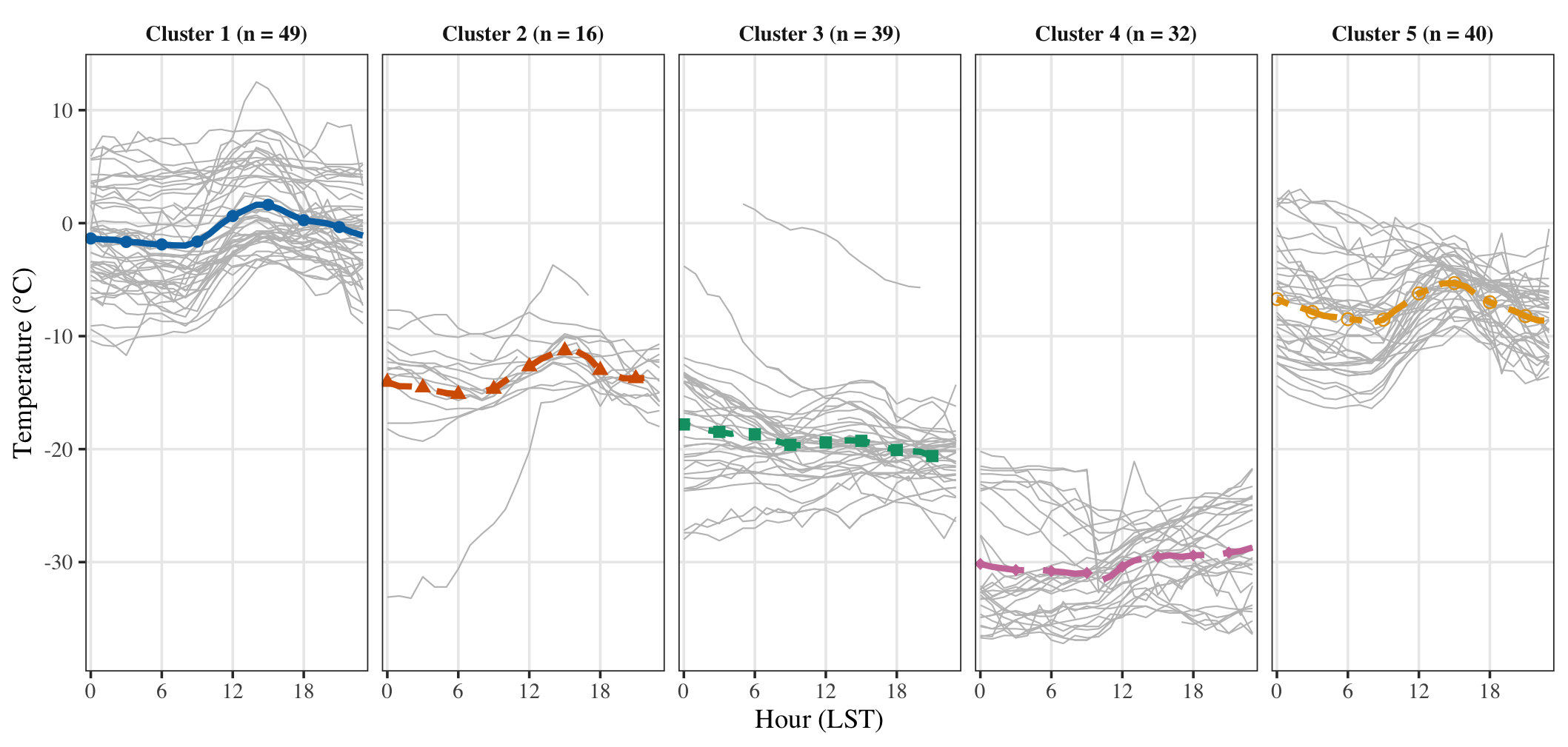}
    \caption{Individual temperature curves by cluster}
    \label{fig:weather_panel}
\end{figure}

In Figure \ref{fig:weather_panel}, we see that cluster 1 has the highest variability of temperature, with curves between approximately $-11$°C and $12$°C and a wide dispersion around the mean curve. Cluster 5 also has a high variability, but its curves follow the same daily cycle as the mean curve. In contrast, cluster 2 has the lowest variability, as most of its curves are close to the mean curve, except for one station whose temperature increases from around $-33$°C to $-16$°C during the day. Cluster 3 curves are concentrated between $-14$°C and $-28$°C, except for one curve that starts at h05:00 with positive values. In cluster 4, the curves are more dispersed in the morning and closer to each other after h12:00. This figure shows that the variability of the temperature differs across clusters, and that some stations with atypical curves.

 
From the results presented in Table \ref{tab:weather_tmc}, we can see that overall the mean MAP is 0.9874 and 167 of the 176 stations (94.9\%) have a MAP above 90\%. Only  2 stations have a MAP below 70\%. The mean MAPs for all the clusters are over 0.97. 
\begin{table}[H]
\centering
\caption{Summary of maximum posterior probabilities by cluster}
\label{tab:weather_tmc}
\resizebox{\textwidth}{!}{%
\begin{tabular}{cccccccc}
\hline
Cluster & Number of stations & Mean MAP & Std. dev. &
Minimum & Maximum &
$N(\mathrm{MAP} \geq 0.90)$ &
$N(\mathrm{MAP} < 0.70)$ \\
\hline
1 & 49 & 0.9968 & 0.0138 & 0.9103 & 1.0000 & 49  & 0 \\
2 & 16 & 0.9996 & 0.0014 & 0.9945 & 1.0000 & 16  & 0 \\
3 & 39 & 0.9771 & 0.0960 & 0.5179 & 1.0000 & 37  & 2 \\
4 & 32 & 0.9942 & 0.0318 & 0.8197 & 1.0000 & 31  & 0 \\
5 & 40 & 0.9755 & 0.0588 & 0.7652 & 1.0000 & 34  & 0 \\
\hline
Total & 176 & 0.9874 & 0.0557 & 0.5179 & 1.0000 & 167  & 2 \\
\hline
\end{tabular}%
}
\end{table}
 

\section{Conclusions and future work}
\label{sect5}
We extend the funHDDC method to cluster functional data with missing values at random. We develop an EM algorithm and perform imputation and parameter estimation simultaneously. 

On simulated data we compare the proposed method with k-POD and a two-steps method. The two-step method slightly outperform the proposed method, but it requires almost three times more computational time. We also apply the proposed method to cluster gene expression data in the {\it yeastCC} R package and Canadian weather data.

For the gene expression data our clustering method identifies 3 clusters of genes with different expression patterns. The mean curves and individual gene profile shows different patterns of evolution and variability of the gene expression across clusters.  

For the Canadian weather data we find 5 clusters of stations with different temperature patterns on December 31, 2025. The clusters differ mainly in their level of temperature and in the presence or absence of a daily cycle, and they follow a geographic pattern: the coastal stations of the south have the highest temperatures, and the stations of the north have the lowest temperatures and almost no daily variation. We get a high assignment certainty since almost 95\% of the stations have maximum a posteriori probabilities of belonging to a cluster above 90\%. 

Similarly with funHDDC, the proposed method considers mixtures of Gaussian distributions for the coefficients. The same approach can be extended for mixtures of t-distributions as for T-funHDDC (\cite{AntonSmith:2024}, \cite{WangZhangLuoWei:2004}, \cite{LinHoShen:2009}) or contaminated normal distributions (\cite{Amovin-AssagbaGannazJacques:2022}, \cite{TongTortora:2022}, \cite{TongTortora:2024}).
\section*{Acknowledgments}
This work was supported by the Natural Sciences and Engineering Research Council of Canada under Grant DG-2025-04599 (first author) and by MITACS Globalinks grants (the second and the third authors).
\bibliographystyle{apalike}
\bibliography{stat1new}

@article{JacquesPreda2:2014,
  title={Model-based clustering for multivariate functional data},
  author={Jacques, Julien and Preda, Cristian},
  journal={Computational Statistics \& Data Analysis},
  volume={71},
  pages={92--106},
  year={2014},
  publisher={Elsevier}
}

@ARTICLE{JacquesPreda1:2014,
title = {Model-based clustering for multivariate functional data},
author = {Jacques, Julien and Preda, Cristian},
year = {2014},
journal = {Computational Statistics \& Data Analysis},
volume = {71},
number = {C},
pages = {92-106}
}

@article{AntonSmith:2024,
 author = {Anton, C and Smith, I.},
 journal = {Adv Data Anal Classif.},
 number = {3},
 pages = {563--595},
 title = {Model based clustering of functional data via mixtures of  {\it{t}}-distributions},
 volume = {18},
 year = {2024},
}

@article{McNicholasMurphyMcDaidFrost:2010,
  author={McNicholas, P. D. and Murphy, T. B. and McDaid, A. F. and Frost, D.},
  title={{Serial and parallel implementations of model-based clustering via parsimonious Gaussian mixture models}},
  journal={Comput Stat Data Anal.},
  year=2010,
  volume={54},
  number={3},
  pages={711-723},
  month={March}
}

@article{DempsterLairdRubin:1977,
 ISSN = {00359246},
 author = {A. P. Dempster and N. M. Laird and D. B. Rubin},
 journal = {J R Stat Soc Series B Stat Methodol.},
 number = {1},
 pages = {1--38},
 publisher = {[Royal Statistical Society, Wiley]},
 title = {Maximum Likelihood from Incomplete Data via the {EM} Algorithm},
 urldate = {2022-11-08},
 volume = {39},
 year = {1977}
}

@article{Schwarz:1978,
  title={Estimating the dimension of a model},
  author={Schwarz, Gideon},
  journal={Ann. Stat.},
  pages={461--464},
  year={1978},
  publisher={JSTOR}
}

@article{AndrewsMcNicholasSubedi:2011,
title = {Model-based classification via mixtures of multivariate {\it{t}}-distributions},
journal = {Comput Stat Data Anal.},
volume = {55},
number = {1},
pages = {520-529},
year = {2011},
issn = {0167-9473},
doi = {10.1016/j.csda.2010.05.019},
author = {Andrews, J. L. and McNicholas, P. D. and Subedi, S.}
}

@article{JacquesPreda:2014,
author = {Jacques, Julien and Preda, Cristian},
title = {Functional Data Clustering: A Survey},
year = {2014},
issue_date = {September 2014},
publisher = {Springer-Verlag},
address = {Berlin, Heidelberg},
volume = {8},
number = {3},
issn = {1862-5347},
doi = {10.1007/s11634-013-0158-y},
journal = {Adv. Data Anal. Classif.},
month = {sep},
pages = {231–255},
numpages = {25}
}

@article{DelaigleHall:2010,
 author = {Delaigle, Aurore  and Hall, Peter},
 journal = {Ann. Stat.},
 number = {2},
 pages = {1171--1193},
 publisher = {Institute of Mathematical Statistics},
 title = {DEFINING PROBABILITY DENSITY FOR A DISTRIBUTION OF RANDOM FUNCTIONS},
 volume = {38},
 year = {2010}
}

@article {BouveyronJacques:2011,
   AUTHOR = { Bouveyron, Charles and Jacques, Julien}, 
    TITLE = {Model-based clustering of time series in group-specific functional subspaces},
  JOURNAL = {Adv Data Anal Classif. },
 FJOURNAL = {},
   VOLUME = {5},
     YEAR = {2011},
   NUMBER = {4},
    PAGES = {281--300}
}

@article {SchmutzJacquesBouveyronChezeMartin:2020,
author = {Schmutz, A. and Jacques, J. and Bouveyron, C. and Cheze, L. and Martin, P.},
year = {2020},
title = {Clustering multivariate functional data in group-specific functional subspaces},
JOURNAL = {Comput. Stat.},
 FJOURNAL = {},
   VOLUME = {35},
   NUMBER = {},
    PAGES = {1101--1131},
}

@article {Amovin-AssagbaGannazJacques:2022,
author = {Amovin-Assagba, M. and  Gannaz, I. and Jacques, J.},
year = {2022},
title = { Outlier detection in multivariate functional data through a contaminated mixture model},
JOURNAL = {Comput Stat Data Anal.},
 FJOURNAL = {},
   VOLUME = {174},
   NUMBER = {},
    PAGES = {},
}

@book{RamsaySilverman:2006,
  title={Functional Data Analysis},
  author={Ramsay, J. and Silverman, B.W.},
  isbn={9780387227511},
  lccn={2005923773},
  series={Springer Series in Statistics},
  year={2006},
  publisher={Springer New York}
}

@article{Rubin:1976,
  title={Inference and missing data},
  author={Rubin, Donald B},
  journal={Biometrika},
  volume={63},
  number={3},
  pages={581--592},
  year={1976},
  publisher={Biometrika Trust}
}

@book{LittleRubin:2020,
  title={Statistical Analysis with Missing Data},
  author={Little, R.J.A. and Rubin, D.B.},
  series={Wiley Series in Probability and Statistics},
  year={2019},
   edition   = {3nd},
  publisher={Wiley}
}

@book{Buuren:2021,
  title={Flexible Imputation of Missing Data},
  author={Buuren, S.},
  edition   = {2nd},
  series={A Chapman \& Hall book},
  year={2018},
  publisher={CRC Press, Taylor \& Francis Group},
   address   = {Boca Raton}
}

@techreport{GhahramaniJordan:1994,
	title={Learning from incomplete data},
	author={Ghahramani, Zoubin and Jordan, Michael I},
	year={1995},
    institution={Massachusetts Institute of Technology Artificial Intelligence Laboratory \& Center for Biological and Computational Learning Department of Brain and Cognitive Sciences}
    }

@article{LinLiHo:2006,
  title={On fast supervised learning for normal mixture models with missing information},
  author={Lin, Tsung-I and Lee, Jack C and Ho, Hsiu J},
  journal={Pattern Recognition},
  volume={39},
  number={6},
  pages={1177--1187},
  year={2006},
  publisher={Elsevier}
}

@article{WangZhangLuoWei:2004,
  title={Robust mixture modelling using multivariate t-distribution with missing information},
  author={Wang, Hai and Zhang, Quan and Luo, Bin and Wei, Sui},
  journal={Pattern Recognition Letters},
  volume={25},
  number={6},
  pages={701--710},
  year={2004},
  publisher={Elsevier}
}

@article{TongTortora:2022,
  title={Model-based clustering and outlier detection with missing data},
  author={Tong, Hung and Tortora, Cristina},
  journal={Advances in Data Analysis and Classification},
  volume={16},
  number={1},
  pages={5--30},
  year={2022},
  publisher={Springer}
}

@article{TongTortora:2024,
  title={Missing values and directional outlier detection in model-based clustering},
  author={Tong, Hung and Tortora, Cristina},
  journal={Journal of Classification},
  pages={1--34},
  year={2024},
  publisher={Springer}
}

@article{LinHoShen:2009,
  title={Computationally efficient learning of multivariate t mixture models with missing information},
  author={Lin, Tsung-I and Ho, Hsiu J and Shen, Pao S},
  journal={Computational Statistics},
  volume={24},
  number={3},
  pages={375--392},
  year={2009},
  publisher={Springer}
}

@article{TongTartora:2025,
 title={Mixture{M}issing: An {R} Package for Robust and Flexible Model-Based Clustering with Incomplete Data},
 volume={115},
 doi={10.18637/jss.v115.i03},
 number={3},
 journal={Journal of Statistical Software},
 author={Tong, Hung and Tortora, Cristina},
 year={2025},
 pages={1–32}
}

@article{ChiChiBaraniuk:2016,
  title={k-pod: A method for k-means clustering of missing data},
  author={Chi, Jocelyn T and Chi, Eric C and Baraniuk, Richard G},
  journal={The American Statistician},
  volume={70},
  number={1},
  pages={91--99},
  year={2016},
  publisher={Taylor \& Francis}
}

@article{Serafini:2020,
  title={Handling missing data in model-based clustering},
  author={Serafini, Alessio and Murphy, Thomas Brendan and Scrucca, Luca},
  journal={arXiv preprint arXiv:2006.02954},
  year={2020}
}

@article{spellman:1998,
  author  = {Spellman, Paul T. and Sherlock, Gavin and Zhang, Michael Q. and
             Iyer, Vishwanath R. and Anders, Kirk and Eisen, Michael B. and
             Brown, Patrick O. and Botstein, David and Futcher, Bruce},
  title   = {Comprehensive Identification of Cell Cycle-Regulated Genes of the
             Yeast {Saccharomyces cerevisiae} by Microarray Hybridization},
  journal = {Molecular Biology of the Cell},
  year    = {1998},
  volume  = {9},
  number  = {12},
  pages   = {3273--3297},
  doi     = {10.1091/mbc.9.12.3273},
  pmid    = {9843569}
}

 \end{document}